\documentclass[%
 reprint,
 amsmath,amssymb,
 aps,
]{revtex4-2}

\usepackage{graphicx}%
\usepackage{dcolumn}%
\usepackage{bm}%
\usepackage{tikz}
\usetikzlibrary{decorations.pathmorphing,patterns,arrows.meta,positioning,fit,calc}

\begin{document}

\title{Cochlear Stability and Frequency Selectivity with an Untuned Amplifier in a Viscous Organ of Corti Complex}

\author{Yasuki Murakami}
\email{murakami@design.kyushu-u.ac.jp}
\affiliation{Faculty of Design, Kyushu University, 4-9-1 Shiobaru, Minami-ku, Fukuoka 815-8540, Japan}

\date{\today}%

\begin{abstract}
Sensory organs often amplify weak signals with active processes, and strong amplification risks self-sustained oscillation. In the mammalian cochlea, the outer hair cells amplify sound strongly enough to induce spontaneous oscillation. The cochlea must therefore confine the amplification of each frequency to its characteristic place and must remain stable. Most theories assign both tasks to the active element, through a force tuned to each place or through cells held at the edge of an instability. Since Gold, the viscosity of the cochlea has mostly been regarded as a loss that the active process must overcome. The question is whether a viscous passive structure can perform both tasks, so that the active element only supplies power. A linear, two-dimensional model of the cochlea shows that an organ of Corti complex as viscous as the tectorial membrane enables an untuned active force, proportional to the local velocity of the basilar membrane, to generate the gain and the frequency selectivity of a sensitive cochlea while the model remains stable. The traveling wave, not a tuned force, confines the amplification to the neighborhood of the peak of each tone. Between its two absorbing ends, every section of the model is unstable in isolation, whereas the assembled model is stable. A uniform increase of the active force by about 30\% destabilizes the model. The viscous loss of the complex rises steeply as the wave shortens near its peak, so that the viscosity limits the gain.
\end{abstract}

\maketitle

\section{Introduction}
The mammalian cochlea amplifies sound with an active process strong enough to induce spontaneous oscillation of the cochlea. At low sound levels and at the place where a given frequency peaks, the vibration of the basilar membrane (BM) exceeds the vibration of the stapes by more than 50~dB. The vibration of the BM is sharply tuned. As the sound level rises, the vibration increases compressively and the tuning broadens. After death, the gain, the compression, and the sharp tuning disappear~\cite{robles2001,overstreet2002}. Gold first proposed the active process~\cite{gold1948}. The active process is also detected in the ear canal as otoacoustic emissions~\cite{kemp1978}. Some otoacoustic emissions are spontaneous: the cochlea emits sound in the absence of any stimulus~\cite{shera2003}. The motor of the active process is the outer hair cells (OHCs). The OHCs elongate and contract in response to changes in their membrane potential~\cite{brownell1985,ashmore1987}. Amplification and spontaneous oscillation thus originate from a common source. The central question is therefore how the forces of the OHCs amplify a traveling wave without destabilizing the cochlea~\cite{hudspeth2008,rabbitt2020,puria2025}.

Most theories assign both the selection of the frequency and the stability to the active element. Passive models of the cochlea do not reproduce the responses of the sensitive cochlea. In a model whose partition can only absorb acoustic energy, the peak of the response is limited in magnitude, and a sharply rising response is impossible~\cite{deboer1983}. In mechanical models, the active process is therefore represented as a negative damping of the partition. The negative damping injects power into the wave~\cite{neely1986,zweig1991}. Negative damping imposes two requirements. First, each frequency must be amplified only near its characteristic place. Second, the cochlea as a whole must not oscillate in the absence of sound. Mechanical models satisfy both requirements with an active force tuned to the local characteristic frequency~\cite{neely1986,zweig1991,zweig2015}. The theory of critical oscillators addresses the balance between negative damping and stability in general terms, independently of the details of the mechanics. A Hopf bifurcation marks the boundary between stability and instability. An oscillator poised at a Hopf bifurcation amplifies weak stimuli and responds compressively, regardless of its mechanics~\cite{eguiluz2000,camalet2000,hudspeth2010}. However, the theory of critical oscillators also imposes two conditions when combined with the traveling wave. Each oscillator must be tuned to the local characteristic frequency~\cite{duke2003,magnasco2003,kern2003}. Each oscillator must also be held near the critical point without destabilizing the cochlea as a whole~\cite{camalet2000,momi2025}. Both the mechanical models and the theory of critical oscillators thus attribute the tuning and the stability to the active element.

A division of labor between the passive structure and the active element is plausible. In the division of labor, the passive structure determines where each frequency is amplified and maintains the stability, and the active element supplies power without a tuning of its own. The likely agent of stabilization is viscous dissipation inside the organ of Corti complex. The passive structure already maps each frequency onto a place, because the stiffness of the partition decreases from base to apex. A viscous loss that grows as the wave shortens dissipates power near the peak of the wave. The active element also injects power near the peak. In a model with an untuned negative damping of the BM, the viscosity of the fluid yielded a stable response of high gain~\cite{sisto2021}. However, realistic shifts of the peak and realistic delays required a fluid ten times more viscous than water. The additional loss was attributed to the organ of Corti~\cite{sisto2021}. Indeed, a finite-element model of the microstructure of the organ of Corti locates most of the dissipation of the cochlea inside the organ of Corti complex, not in the fluid of the scalae~\cite{prodanovic2019}. Within the complex, the tectorial membrane (TM) is a gel with a shear viscosity more than a hundred times the viscosity of water~\cite{ghaffari2007}. In a model, the coupling of neighboring sections by the TM stabilizes the active cochlea~\cite{meaud2010}. Mice with altered TMs differ from normal mice in cochlear tuning~\cite{russell2007,sellon2014} and emit sound spontaneously far more often~\cite{cheatham2014,cheatham2018}.

The viscosity of the fluid, the distribution of the dissipation, and the viscosity of the TM have each been studied. However, the resistance of the complex as a whole cannot be inferred from the individual elements alone. The loss in a viscous body is determined by the deformation of the whole body. Optical coherence tomography reveals that the complex does not move as a rigid body. The largest vibrations of the complex occur in its interior, near the junction of the OHCs and the Deiters cells~\cite{cooper2018}. The motion of the complex has a longitudinal component~\cite{meenderink2022,frost2023,meenderink2025}. The deformations inside the complex have been proposed to mediate the amplification~\cite{altoe2022,guinan2025}. The resistance of an internally deforming complex is determined jointly by the wavelength and by its thickness and viscosity. The resistance should be most significant near the peak, where the wave is shortest. A model of the partition as a beam reproduced the gain and the sharp tuning with a negative damping that is not tuned and a viscous coupling of fourth order along the cochlea~\cite{murakami2026}. However, the beam model has no explicit fluid, and the viscous coupling is an effective term. The origin of the coupling in the structure of the complex was not derived. A gap thus separates the knowledge of the individual elements from the resistance of the complex as a whole. A model of the complex as one viscous body is therefore required to determine whether the complex can stabilize an active element that is not tuned.

The present study demonstrates that a viscous organ of Corti complex enables an untuned active element to generate the gain and the frequency selectivity of a sensitive cochlea while the model remains stable. An untuned active element is defined here as a force proportional to the velocity of the BM, with a coefficient that does not depend on frequency. An untuned element thus has no resonance, no delay, and no filter. The demonstration uses the simplest model of the complex as a viscous body. In the model, the BM is endowed with a negative resistance with the same quality factor at every place. Only the magnitude of the negative resistance varies along the cochlea, in proportion to the natural frequency of each place. A viscous layer with the viscosity of the TM is attached to the BM. Apart from the two ends, each section of the partition is unstable in isolation. However, the assembled model is stable. The viscous layer bends with the wave, and its resistance increases steeply as the wave shortens near the peak. An untuned element, like a tuned element, must act cycle by cycle, and the present study does not address whether the OHCs can do so at high frequencies (Sec.~\ref{sec:limitations}).

\begin{figure*}[tp]
\centering
\includegraphics{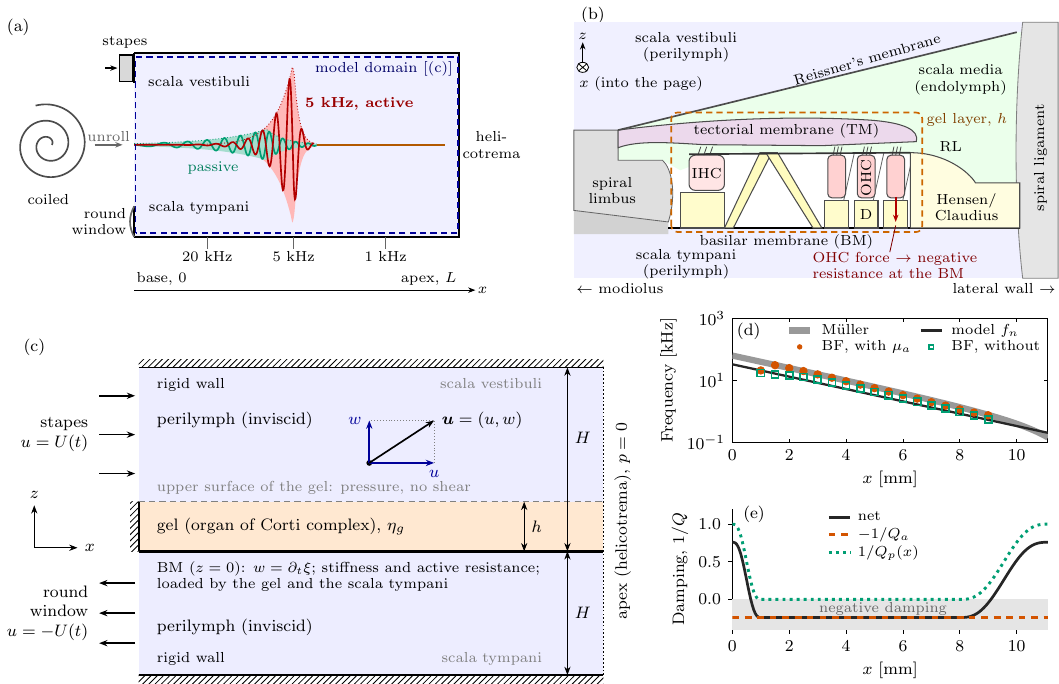}
\caption{\label{fig:model}From the cochlea to the model. (a) The cochlea, coiled and unrolled (schematic), with the traveling waves of a 5-kHz tone with (red) and without (green) the active process. (b) Radial cross section of the organ of Corti complex (schematic, not to scale); $x$ points into the page. The dashed boxes in (a) and (b) mark the parts represented by the model. (c) Box of the model (heights not to scale): the perilymph of the scala vestibuli above the BM, the perilymph of the scala tympani below the BM, and the gel on the BM. The pressure of the perilymph of the scala vestibuli acts on the upper surface of the gel, and the pressure of the perilymph of the scala tympani acts on the BM. The stapes drives the perilymph at $x=0$, and the round window releases the displaced volume. The pressure vanishes at the apex. The fluid velocity $\bm{u}$ has the longitudinal component $u$ and the transverse component $w$. The BM is massless and has a local stiffness and a resistance, Eq.~(\ref{eq:bm}). (d) Place--frequency map, Eq.~(\ref{eq:map}): the original map of M\"uller~\cite{muller1996} (gray) and the exponential map of the model, $f_n$ with $K=0$ (black), with the best frequencies (BFs) of the responses with the negative resistance ($Q_a=4.16$) and without the negative resistance ($1/Q_a=0$), every 0.5~mm from 1 to 9~mm. The BF with the negative resistance is the CF of the place. (e) Damping of the BM relative to $m\omega_n$: the net value (solid), the sum of the active part, $-1/Q_a$ (dashed), and the passive part, $1/Q_p(x)$, Eq.~(\ref{eq:cp}) (dotted), which is confined to the two ends. The shaded band marks negative damping.}
\end{figure*}

\section{Model}

\subsection{From the cochlea to the model}
\label{sec:anatomy}
The cochlea is a fluid-filled duct coiled into a spiral [Fig.~\ref{fig:model}(a)]. In the gerbil, the length of the cochlea along the BM is 11.1~mm~\cite{muller1996}. The cochlear partition divides the duct along its length into the scala vestibuli above and the scala tympani below. The two scalae connect at the helicotrema at the apex. The stapes drives the fluid through the oval window at the base, and the round window releases the displaced volume. Sound therefore generates a pressure difference across the partition. The pressure difference travels from the base toward the apex as a wave~\cite{robles2001}. The partition becomes more compliant toward the apex. The wave of each frequency therefore grows as the wave travels, peaks at the characteristic place of the frequency, and decays beyond the characteristic place. High frequencies thus peak near the base, and low frequencies peak near the apex. In the gerbil, 20, 5, and 1~kHz peak at 2.5, 5.5, and 8.6~mm from the base~\cite{muller1996}, the places marked in Fig.~\ref{fig:model}(a).

The partition is not a single membrane but the organ of Corti complex [Fig.~\ref{fig:model}(b)]. The inner hair cells (IHCs) and the OHCs are located on the BM. The pillar cells and the Deiters cells (D) support the hair cells. The apical surfaces of the hair cells form the reticular lamina (RL). The TM lies above the RL. The TM is a hydrated gel attached to the spiral limbus. Figure~\ref{fig:model}(a) sketches the effect of the active process on the wave of a 5-kHz tone. With the active process (red), the wave grows larger and peaks more sharply and more apically than without the active process (green).

\subsection{Geometry}\label{sec:geometry}
The model unrolls the gerbil cochlea [Fig.~\ref{fig:model}(a)]. The parts marked by the dashed boxes in Figs.~\ref{fig:model}(a) and \ref{fig:model}(b) are represented in a two-dimensional box, $0<x<L$ and $-H<z<H$ [Fig.~\ref{fig:model}(c)]. The coordinate $x$ is the distance from the stapes, and $z$ is the height above the BM. The BM lies at $z=0$ and separates the scala vestibuli, $0<z<H$, from the scala tympani, $-H<z<0$. Both scalae contain perilymph. The thickness $H$ of each scala is the cross-sectional area of the scala vestibuli divided by the width of the BM near the 20-kHz place.

A layer of thickness $h$ on the upper face of the BM represents the organ of Corti complex as a whole: the BM, the organ of Corti with the supporting cells, and the TM [Fig.~\ref{fig:model}(b)]. The layer is called the gel, after the TM. The BM is the lower surface of the gel. The force of the OHCs acts on the BM as a negative resistance [Eq.~(\ref{eq:bm})]. The thickness of the gel is assumed to be $h=42$~$\mu$m. The assumed value is comparable to the thickness of the TM in the unfixed gerbil cochlea, 38--50~$\mu$m~\cite{edge1998}. The gel lies on one side of the BM only, as the organ of Corti complex does [Fig.~\ref{fig:model}(b)].

The perilymph acts on the two faces of the partition. The gel is thin compared with the scalae, $h/H=0.04$, and the thickness of the gel is neglected in the geometry of the scalae. The pressure of the perilymph of the scala vestibuli acts on the upper surface of the gel, and the pressure of the perilymph of the scala tympani acts on the lower face of the BM [Eqs.~(\ref{eq:bm}) and (\ref{eq:interface})]. The gel transmits the pressure on its upper surface to the BM. The perilymph is inviscid and exerts no shear on the gel. The gel is thus deformed both by the motion of the BM and by the pressure on its upper surface.

\subsection{Governing equations}\label{sec:equations}
The perilymph is an incompressible, inviscid fluid of density $\rho$. In both scalae, the velocity $\bm{u}=(u,w)$ and the pressure $p$ of the perilymph satisfy
\begin{subequations}\label{eq:euler}
\begin{align}
\rho\,\partial_t\bm{u}&=-\nabla p,
\label{eq:euler_m}\\
\nabla\cdot\bm{u}&=0.
\label{eq:euler_c}
\end{align}
\end{subequations}
The gel is an incompressible Newtonian fluid of the same density and of viscosity $\eta_g$. In the gel, $0<z<h$, the velocity $\bm{u}_g=(u_g,w_g)$ and the pressure $p_g$ satisfy
\begin{subequations}\label{eq:stokes}
\begin{align}
\rho\,\partial_t\bm{u}_g&=-\nabla p_g+\eta_g\nabla^2\bm{u}_g,
\label{eq:momentum}\\
\nabla\cdot\bm{u}_g&=0.
\label{eq:continuity}
\end{align}
\end{subequations}
The convective terms are omitted, because the sound-evoked displacements are far smaller than the wavelength. The unsteady term is retained in the gel, so that Eq.~(\ref{eq:momentum}) is the unsteady Stokes equation.
The gel has no elastic modulus. The gel is therefore a viscous liquid, not a gel in the rheological sense, which would require a shear modulus. The name refers only to the TM. The viscosity of the gel is assumed to be $\eta_g=0.2$~Pa\,s. The assumed value is comparable to the shear viscosity of the isolated TM of the mouse, 0.11--0.26~Pa\,s, obtained from traveling waves on the TM~\cite{ghaffari2007}. The viscosity of the perilymph is neglected. The elasticity of the complex enters the model only through the local stiffness of the BM [Eq.~(\ref{eq:bm})]. The local stiffness represents the radial stiffness of the complex. A point load deflects only a narrow radial strip of the BM~\cite{voldrich1978}. Along the cochlea, the gel resists deformation only by its viscosity. The model thus isolates the viscous response of the complex. The effect of a longitudinal elasticity of the complex is not examined.

\subsection{The basilar membrane and the active force}\label{sec:bm}
The gel in Eq.~(\ref{eq:momentum}) represents the inertia of the organ of Corti complex, and the BM itself is massless. A local stiffness and a resistance balance the forces that the perilymph and the gel exert on the BM. Both act on the BM displacement $\xi(x,t)$, which is positive toward the scala vestibuli:
\begin{equation}
	\omega_n^2\,\xi-\mu_a\,\partial_t\xi+\mu_p\,\partial_t\xi
	=-\frac{1}{m}\big[p_g(x,0,t)-p(x,0^-,t)\big].
\label{eq:bm}
\end{equation}
The right-hand side is the difference between the pressure of the gel on the upper face of the BM and the pressure of the perilymph of the scala tympani on its lower face. The viscous normal stress of the gel vanishes on the BM, because the gel does not slip on the BM [Eq.~(\ref{eq:bc_bm})], so that the gel acts on the BM only through its pressure. The pressure of the perilymph of the scala vestibuli acts on the upper surface of the gel [Eq.~(\ref{eq:interface})] and reaches the BM through the gel. For waves long compared with the thickness of the gel, the gel transmits this pressure nearly unchanged, and the right-hand side approaches the pressure difference of the perilymph across the partition plus the stress of the flow in the gel. For shorter waves, the gel transmits only a part of the pressure (Appendix~\ref{app:numerics}).
Here $\omega_n(x)=2\pi f_n(x)$ is the local natural frequency of place $x$, and $m$ is a reference mass that determines the stiffness $m\omega_n^2$ and the resistances,
\begin{equation}
\mu_a=\frac{\omega_n}{Q_a},\qquad
\mu_p=\frac{\omega_n}{Q_p(x)},\qquad
m=\rho h+m_a .
\label{eq:resist}
\end{equation}
The added mass $m_a$ represents the fluid loading in the effective mass. The added mass is chosen so that the response without the negative resistance peaks near $f_n$. From 1.5 to 8~mm, the BF without the negative resistance is 0.9--1.3 times $f_n$. The choice of $m_a$ sets the scale of $f_n$, $Q_a$, and $Q_h$, because the model contains $m$ only in $m\omega_n^2$, $m\mu_a$, and $m\mu_p$.

With $Q_a>0$, the term $-\mu_a\partial_t\xi$ is a negative resistance that represents the OHCs. The negative resistance is untuned: the coefficient $\mu_a$ does not depend on frequency, and the force has no resonance, no delay, and no filter. The quality factor $Q_a$ is the same at every place. Only the magnitude of the negative resistance, $m\omega_n/Q_a$, varies along the cochlea. The magnitude is a fixed fraction, $1/Q_a$, of $m\omega_n$, the reactance of the stiffness at the natural frequency. The magnitude therefore decreases by a factor of 158 from the base to the apex, as $\omega_n$ does. The negative resistance acts at the lower surface of the gel and amplifies the motion of the whole complex. The negative resistance is proportional to the BM velocity at all amplitudes, because the saturation of the force of the OHCs is omitted. The model is therefore linear and describes the responses to sounds of low level. In a sensitive cochlea, the BM vibration at the characteristic place grows linearly below 40~dB SPL~\cite{ren2001}.

The term $\mu_p\partial_t\xi$ is a passive resistance at the two ends of the cochlea. The passive resistance is a functional element of the model. The model has a finite length, and a wave that reaches either end is reflected. A negative resistance extended to the ends amplifies the reflected waves and induces unstable modes at the ends. The passive resistance absorbs the waves near the ends and suppresses the modes. The parameters $Q_h$, $x_b$, and $x_s$ were chosen so that no mode at either end is unstable at the given $Q_a$. Without the apical part of the passive resistance, the model oscillates spontaneously at the apical end. The basal part widens the margin of stability (Appendix~\ref{app:stability}). The passive resistance is given by
\begin{equation}
\frac{1}{Q_p(x)}=\frac{1}{Q_h}
\begin{cases}
S\big((x_b-x)/x_b\big), & x<x_b,\\
0, & x_b\le x\le x_s,\\
S\big((x-x_s)/(L-x_s)\big), & x>x_s,
\end{cases}
\label{eq:cp}
\end{equation}
with $S(\zeta)=6\zeta^5-15\zeta^4+10\zeta^3$. All properties of the model vary smoothly along the cochlea.

A section of the partition that carries the reference mass $m$ and is not coupled to the other sections obeys $\partial_t^2\xi+(\mu_p-\mu_a)\,\partial_t\xi+\omega_n^2\xi=0$. Where $\mu_a$ exceeds $\mu_p$, the oscillation of the section grows. A section with $\mu_a>\mu_p$ is called unstable in isolation [Fig.~\ref{fig:model}(e)].

The response of a place $x$ to a stapes velocity $U(t)=\mathrm{Re}\,[\hat U e^{i\omega t}]$ of frequency $f=\omega/2\pi$ is the transfer function from the stapes velocity to the BM velocity,
\begin{equation}
H(x,f)=\frac{\widehat{\partial_t\xi}(x,f)}{\hat U},
\label{eq:transfer}
\end{equation}
where the hat denotes the complex amplitude. The magnitude $|H|$ is the gain of the place. The frequency at which the gain is largest is the best frequency (BF) of the place. The BF at the operating point, $Q_a=4.16$ (Table~\ref{tab:param}), is the characteristic frequency (CF) of the place. The value $Q_a=4.16$ and the amplitude $A$ of the place--frequency map (Sec.~\ref{sec:map}) were adjusted together so that the 2.5-mm place has a CF of 20~kHz and a gain of 75~dB, a physiologically plausible gain [Fig.~\ref{fig:click}(b)]. The sharpness of tuning is measured by $Q_{10}$, the BF divided by the bandwidth 10~dB below the maximum of the gain.

The model consists of Eqs.~(\ref{eq:euler})--(\ref{eq:cp}) and the conditions of Eqs.~(\ref{eq:bc_stapes})--(\ref{eq:interface}). The model is solved in the frequency domain (Appendix~\ref{app:numerics}). A model is said to oscillate spontaneously when an oscillatory mode grows in time (Appendix~\ref{app:stability}).

\subsection{Boundary conditions}\label{sec:bc}
The stapes drives the perilymph of the scala vestibuli through the oval window at $x=0$. The round window spans the scala tympani at $x=0$ and releases the volume displaced by the stapes:
\begin{equation}
u(0,z,t)=
\begin{cases}
U(t), & 0<z<H,\\
-U(t), & -H<z<0.
\end{cases}
\label{eq:bc_stapes}
\end{equation}
At the apex, the helicotrema connects the scalae, and the pressure of the perilymph vanishes,
\begin{equation}
p(L,z,t)=0 .
\label{eq:bc_apex}
\end{equation}
The upper and the lower walls are rigid,
\begin{equation}
w=0\qquad\text{at } z=H \text{ and at } z=-H .
\label{eq:bc_top}
\end{equation}
The BM moves only transversely. The perilymph of the scala tympani moves with the BM, and the gel is fixed to the BM:
\begin{equation}
\begin{gathered}
w(x,0^-,t)=\partial_t\xi(x,t),\\
u_g(x,0,t)=0,\qquad w_g(x,0,t)=\partial_t\xi(x,t),
\end{gathered}
\label{eq:bc_bm}
\end{equation}
where $\xi$ is the BM displacement of Eq.~(\ref{eq:bm}). The perilymph of the scala vestibuli rests on the upper surface of the gel. The perilymph moves with the surface and loads it with its pressure. The perilymph is inviscid and exerts no shear on the surface. Because the thickness of the gel is neglected in the geometry of the scalae, the perilymph just above the partition, $z=0^+$, is in contact with the upper surface of the gel, $z=h$:
\begin{equation}
\begin{gathered}
w(x,0^+,t)=w_g(x,h,t),\\
\eta_g\,(\partial_zu_g+\partial_xw_g)\big|_{z=h}=0,\\
\big({-p_g}+2\eta_g\,\partial_zw_g\big)\big|_{z=h}=-p(x,0^+,t).
\end{gathered}
\label{eq:interface}
\end{equation}
The second condition states that the shear stress of the gel vanishes on the upper surface, and the third that the normal stress of the gel balances the pressure of the perilymph.
The gel does not flow through its basal end, because the stapes acts on the perilymph, not on the organ of Corti complex. The basal end exerts no shear on the transverse motion of the gel, so that $u_g=0$ and $\partial_xw_g=0$ at $x=0$. At the apical end, $w_g=0$ and $p_g=0$.

The stress of Eq.~(\ref{eq:interface}) determines how the gel resists the motion of the BM. Without the pressure of the perilymph, $p=0$ in Eq.~(\ref{eq:interface}), and for a BM velocity $\partial_t\xi=Ve^{ikx}$, the slow viscous flow in the gel opposes the motion of the BM with a normal stress $R(k)V$, where (Appendix~\ref{app:gel})
\begin{equation}
\begin{aligned}
R(k)&=\eta_g\,k\,\frac{\sinh 2kh-2kh}{\cosh^2kh+(kh)^2}\\
&\simeq\tfrac43\,\eta_g h^3k^4\quad(kh\ll1).
\end{aligned}
\label{eq:Rgel}
\end{equation}
The gel thus acts as a viscous resistance that depends on the wavelength. For waves long compared with the thickness of the gel, the BM bends the gel. Because the lower surface of the gel is fixed to the BM, the parts of the gel farther from the BM move farther along the cochlea, as in a bent beam. The longitudinal velocity vanishes at the BM, is largest at the upper surface, and grows in proportion to the height, $u_g\simeq-z\,\partial_x\partial_t\xi$. Each part of the gel then stretches and contracts along the cochlea, at a rate proportional to the product of the height and the rate of change of the curvature. The shear components cancel nearly completely. The viscous dissipation is proportional to the square of the rate of stretching, and the integral of the dissipation over the thickness yields the resistance $\tfrac43\eta_gh^3k^4$. The cube of the thickness expresses the larger stretching of the upper parts of a thicker gel. The fourth power of the wavenumber expresses the resistance of the gel to a change of its curvature. The resistance of the gel is therefore negligible where the wave is long and rises steeply as the wave shortens. The product $kh$ measures the thickness of the gel relative to the wavelength. Equation~(\ref{eq:Rgel}) omits the inertia of the gel. With the inertia, the gel also acts on the BM as a mass (Appendix~\ref{app:gel}).

\subsection{Place--frequency map}\label{sec:map}
The map of M\"uller for the gerbil~\cite{muller1996} is
\begin{equation}
f_n(x)=A\big[10^{a(1-x/L)}-K\big],
\label{eq:map}
\end{equation}
with $A=398$~Hz, $a=2.2$, $K=0.631$, and $L=11.1$~mm. The map steepens toward the apex, where its logarithmic slope reaches 2.7 times the slope at the base. The model uses $K=0$, so that $f_n$ is exponential in $x$ (Table~\ref{tab:param}), and its apical end deviates from the original map [Fig.~\ref{fig:model}(d)]. With the amplitude $A=208$~Hz, the CF of the 2.5-mm place is 20~kHz, as in the original map. The natural frequency of the 2.5-mm place is $f_n=10.5$~kHz. The BF without the negative resistance is 12.8~kHz, and the negative resistance raises the BF by 0.6~octave [Fig.~\ref{fig:tuning}(b)].

\begin{table}[t]
\caption{\label{tab:param}Parameters of the model. Assumed: properties of the gel, comparable to the values measured for the TM~\cite{edge1998,ghaffari2007} (see text). Fitted: model parameters without a direct physical counterpart, chosen in the present work (see text).}
\begin{ruledtabular}
\begin{tabular}{llll}
Symbol & Value & Meaning & Ref.\\
\hline
$L$ & 11.1~mm & length of the BM & \cite{muller1996}\\
$h$ & 42~$\mu$m & gel thickness & assumed\\
$H$ & 1~mm & thickness of each scala & \cite{thorne1999,edge1998}\\
$\rho$ & $1$~g\,cm$^{-3}$ & density & water\\
$\eta_g$ & 0.2~Pa\,s & viscosity of the gel & assumed\\
$A$ & 208~Hz & amplitude of the map & fitted\\
$a$ & 2.2 & slope of the map & \cite{muller1996}\\
$K$ & 0 & offset of the map & see text\\
$m_a$ & 0.0288~g\,cm$^{-2}$ & added mass & fitted\\
$Q_a$ & 4.16 & active quality factor & fitted\\
$Q_h$ & 1 & passive $Q$ at the two ends & fitted\\
$x_b$ & 1~mm & end of $1/Q_p$ at the base & fitted\\
$x_s$ & 8~mm & onset of $1/Q_p$ at the apex & fitted\\
\end{tabular}
\end{ruledtabular}
\end{table}

\section{Results}

\subsection{Cochlear traveling wave}\label{sec:hallmarks}

\begin{figure*}[ht]
	\centering
	\includegraphics{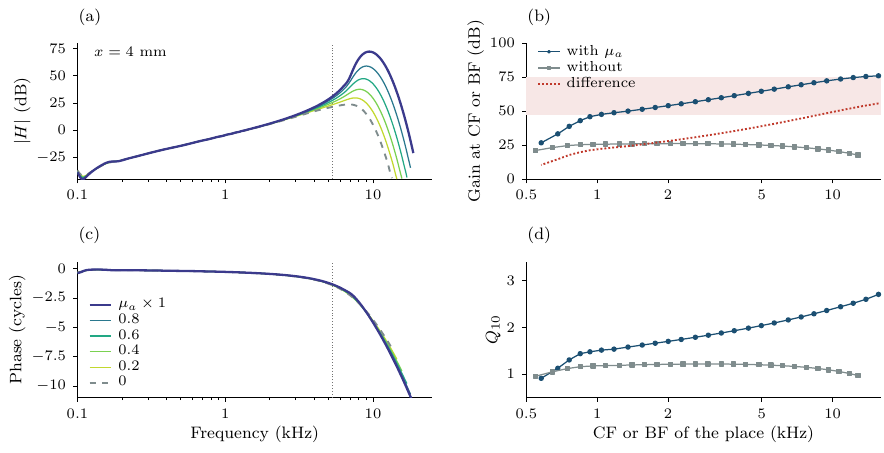}
	\caption{\label{fig:click}Responses of the model. (a) Gain $|H|$, Eq.~(\ref{eq:transfer}), and (c) phase at $x=4$~mm: at the operating point (thick), without the negative resistance (dashed), and with the negative resistance multiplied by 0.8--0.2 (thin, dark to light); the dotted line marks $f_n$. (b) Gain and (d) $Q_{10}$ versus the CF with the negative resistance (circles) and versus the BF without the negative resistance (squares), over the frequency range covered by both; dotted line in (b), difference of the two gains at the same place, versus the CF; shaded band, gains measured at basal sites of sensitive cochleae~\cite{robles2001}.}
\end{figure*}

Figures~\ref{fig:click}(a), \ref{fig:click}(b), \ref{fig:click}(c), and \ref{fig:click}(d) show the responses at the operating point. The gain rises with frequency, peaks at the CF, and falls steeply above the CF. The CF follows the place--frequency map [Fig.~\ref{fig:model}(d)] and lies above the local natural frequency $f_n$. From 3~mm toward the apex, the gain at the CF and $Q_{10}$ decrease. At 2.5~mm, in the basal turn, the gain at the CF is 75~dB. At the same place, $Q_{10}$ is 3.0. On the BM in the basal turn of the gerbil, $Q_{10}$ is about 3 at low sound levels~\cite{ren2001}.

Without the negative resistance, the responses are broadly tuned and the gain is small [Figs.~\ref{fig:click}(b) and \ref{fig:click}(d)]. The negative resistance therefore supplies most of the gain, and the added gain is largest in the basal turn. The BF without the negative resistance lies below the CF [Fig.~\ref{fig:tuning}(b)]. Between 2.5 and 4~mm, the difference is 0.6--0.5~octave. After death, the response of a basal place peaks about half an octave below the CF~\cite{robles2001,ren2001,overstreet2002}. Toward the apex, the difference is smaller.

At 4~mm, the responses with and without the negative resistance differ by 0.7~dB and 0.02~cycle two octaves below the CF and by 6~dB one octave below the CF [Figs.~\ref{fig:click}(a) and \ref{fig:click}(c)]. The negative resistance therefore changes the response mainly within an octave of the CF, although $Q_a$ is the same at every place and at every frequency [Eq.~(\ref{eq:bm})]. Near and above the CF, the phase falls more steeply with the negative resistance than without the negative resistance. Figure~\ref{fig:suppression} shows where the amplification accumulates.

\subsection{Gain and tuning}\label{sec:tuning}

\begin{figure*}[ht]
	\centering
	\includegraphics{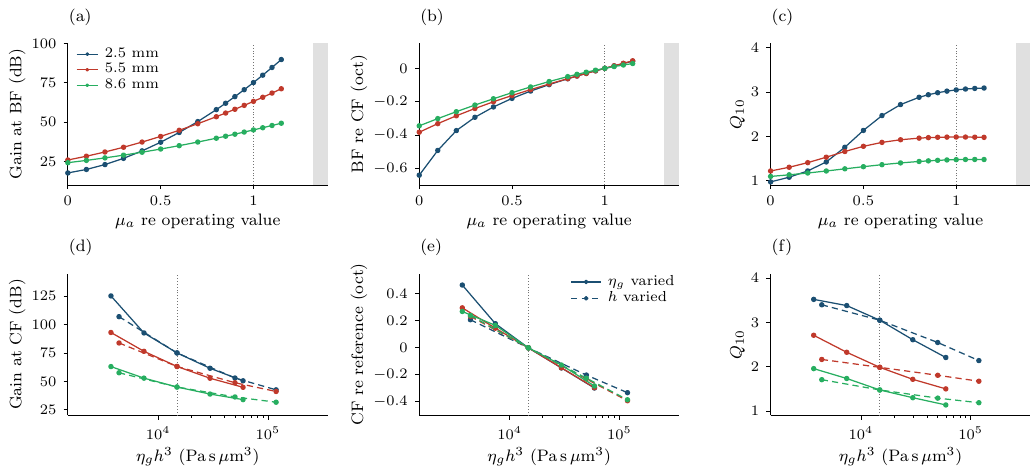}
	\caption{\label{fig:tuning}Gain and tuning. (a) Gain at the BF, (b) BF relative to the CF, and (c) $Q_{10}$ at 2.5, 5.5, and 8.6~mm versus the strength of the negative resistance; shaded range, spontaneous oscillation. (d) Gain at the CF, (e) CF relative to the CF at the reference parameters, and (f) $Q_{10}$ at the operating strength versus $\eta_gh^3$, when the viscosity $\eta_g$ of the gel is varied at the reference thickness (solid) and the thickness $h$ at the reference viscosity (dashed), with the reference mass $m$ fixed. Colors as in (a). The dotted lines mark the operating point.}
\end{figure*}

The model is linear, and the responses of the model do not depend on the level of the stimulus. In the cochlea, the force of the OHCs saturates as the level rises. The gain then falls, the tuning broadens, and the peak of the wave moves toward the base~\cite{robles2001,ren2001}. The model can show the effect of a weaker active force [Figs.~\ref{fig:click}(a), \ref{fig:click}(c), and \ref{fig:tuning}(a)--\ref{fig:tuning}(c)]. As the negative resistance weakens, the gain falls, the BF moves down, and the tuning broadens. At 2.5~mm, $Q_{10}$ falls from 3.0 to 1.0 when the negative resistance is removed [Fig.~\ref{fig:tuning}(c)]. The response well below the BF does not change. The gain rises more steeply as the negative resistance strengthens. The BF and $Q_{10}$ change mainly at small strengths and approach saturation near the operating point. A change of the negative resistance by 15\% everywhere changes the gain at the BF at 2.5~mm by 13--15~dB. The same change shifts the BF by less than 0.05~octave from the CF and changes $Q_{10}$ by less than 4\% [Figs.~\ref{fig:tuning}(a)--\ref{fig:tuning}(c)]. Near the operating point, the strength of the negative resistance thus sets the gain but hardly the CF or $Q_{10}$.

The gel determines the gain, the CF, and $Q_{10}$ together [Figs.~\ref{fig:tuning}(d)--\ref{fig:tuning}(f)]. The resistance of the gel is determined by its viscosity and its thickness, and for long waves by the combination $\eta_gh^3$ [Eq.~(\ref{eq:Rgel})]. The viscosity $\eta_g$ was varied by a factor of 64, from above the shear viscosity measured for the TM~\cite{ghaffari2007} down to a sixteenth of the reference value. At the two lowest viscosities, the model oscillates spontaneously at the operating strength of the negative resistance. Figures~\ref{fig:tuning}(d)--\ref{fig:tuning}(f) show the remaining sixteenfold range, from 0.05 to 0.8~Pa\,s, at the reference thickness, and thicknesses from 28 to 84~$\mu$m at the reference viscosity. The reference mass $m=\rho h+m_a$ was held fixed, so that the stiffness and the resistances of the BM do not change with $h$ [Eq.~(\ref{eq:resist})]. The mass of the gel changes with $h$.

A smaller $\eta_gh^3$ raises the gain, raises the CF, and sharpens the tuning [Figs.~\ref{fig:tuning}(d)--\ref{fig:tuning}(f)]. When $\eta_g$ rises from 0.05 to 0.8~Pa\,s, the gain at the CF at 2.5~mm falls from 125 to 50~dB, and $Q_{10}$ falls from 3.5 to 2.2. Without the negative resistance, a sixteenfold change of $\eta_g$ changes the gain by less than 5~dB, and $Q_{10}$ stays between 0.8 and 1.3. The gel therefore acts on the gain and the tuning mainly through the amplified wave.

The CF is nearly a single function of $\eta_gh^3$ at 5.5 and 8.6~mm [Fig.~\ref{fig:tuning}(e)]. For 14 pairs of models with the same $\eta_gh^3$, one at the reference viscosity with $h$ from 28 to 67~$\mu$m and the other at the reference thickness, the CFs differ by less than 0.04~octave at these two places and by up to 0.17~octave at 2.5~mm. The gain and $Q_{10}$ are less closely functions of $\eta_gh^3$ [Figs.~\ref{fig:tuning}(d) and \ref{fig:tuning}(f)]. The gains of the pairs differ by up to 8, 5, and 3~dB at 2.5, 5.5, and 8.6~mm.

At every viscosity from 0.05 to 0.8~Pa\,s, $Q_{10}$ saturates as the strength of the negative resistance approaches the operating value, as in Fig.~\ref{fig:tuning}(c). The level of saturation falls as the viscosity rises. A gain of 75~dB at 2.5~mm is reached with 0.86 times the operating strength at 0.1~Pa\,s and with 1.48 times the operating strength at 0.8~Pa\,s. At this gain, $Q_{10}$ is 3.3 and 2.3.

\subsection{Amplification by an untuned negative resistance}\label{sec:untuned}

\begin{figure}[t]
	\centering
	\includegraphics{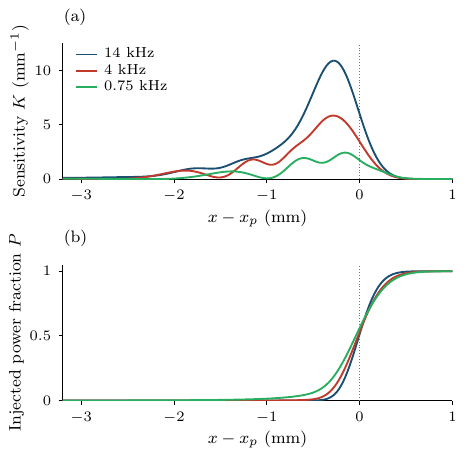}
	\caption{\label{fig:suppression}Where a tone is amplified. Tones of 14, 4, and 0.75~kHz, versus the distance from the peak of each tone, $x_p$. (a) Sensitivity $K$ of the gain at the peak to a local change of the negative resistance at $x$, Eq.~(\ref{eq:sens}), smoothed by a Gaussian filter with a standard deviation of 0.2~mm (Appendix~\ref{sec:coupling}). (b) Fraction $P$ of the power injected by the negative resistance that enters basal to $x$, Eq.~(\ref{eq:power}).}
\end{figure}

Where along the traveling wave does the amplification accumulate? In the mouse, Dewey \textit{et al.}~\cite{dewey2019} addressed the question with two-tone suppression. In the chinchilla, Fisher \textit{et al.}~\cite{fisher2012} inactivated prestin, the motor protein of the OHCs, with light in segments of the cochlea. Both studies concluded that the traveling wave accumulates gain as the wave approaches the peak. In the model, the question can be addressed directly, because the negative resistance can be changed at any place. Two measures are used [Figs.~\ref{fig:suppression}(a) and \ref{fig:suppression}(b)]. The first measure is the sensitivity of the gain at the peak to the negative resistance at $x$. For a tone of frequency $f$ that peaks at $x_p$, the sensitivity is the functional derivative
\begin{equation}
K(x)=\frac{\delta\ln|H(x_p,f)|}{\delta\ln\mu_a(x)} .
\label{eq:sens}
\end{equation}
A small change of the negative resistance from $\mu_a(x)$ to $\mu_a(x)[1+\varepsilon(x)]$ changes the gain at the peak by $\delta\ln|H(x_p,f)|=\int_0^L K(x)\,\varepsilon(x)\,dx$, so that $K$ has the dimension of an inverse length. The sensitivity $K$ is computed from the discretized model (Appendix~\ref{app:numerics}) with one additional solution of the adjoint system for each tone. The second measure is the power that the negative resistance injects into the wave. The force per unit area $m\mu_a\partial_t\xi$ of Eq.~(\ref{eq:bm}) acts on the BM, which moves with the velocity $\partial_t\xi$. Averaged over a cycle, the force injects the power $\tfrac12 m\mu_a|H(x,f)|^2|\hat U|^2$ per unit area. The fraction of the injected power that enters basal to $x$ is
\begin{equation}
P(x)=\frac{\int_0^x \mu_a(x')\,|H(x',f)|^2\,dx'}{\int_0^L \mu_a(x')\,|H(x',f)|^2\,dx'} .
\label{eq:power}
\end{equation}
The fraction $P$ rises from 0 at the stapes to 1 at the apex.

For the tones of 14, 4, and 0.75~kHz, the sensitivity $K$, smoothed as in Fig.~\ref{fig:suppression}(a), is largest 0.16--0.29~mm basal to the peak, whereas the power injected by the negative resistance enters mainly within about 0.5~mm of the peak, on both sides [Fig.~\ref{fig:suppression}(b)]. A change of the negative resistance at any place along the path scales the wave that travels on to the peak, so that $K$ weights each place by the relative change of the wave. The power $P$ weights each place by $\mu_a|H|^2$, which is largest near the peak.

\subsection{The gel layer: a viscous plate in bending that limits the gain}\label{sec:gel}

\begin{figure*}[ht]
	\centering
	\includegraphics{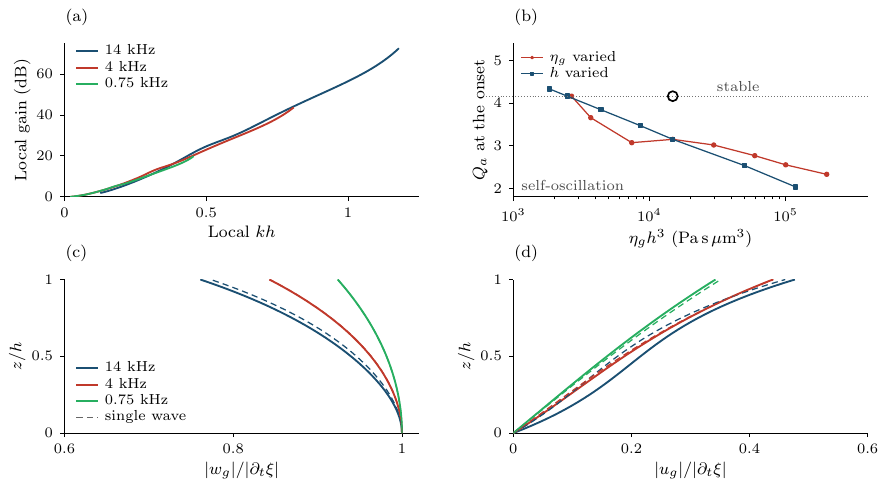}
	\caption{\label{fig:viscosity}Effects of the gel. (a) Local gain, the ratio of the BM velocities with and without the negative resistance, along the traveling waves of tones of 14, 4, and 0.75~kHz versus the local $kh$. (b) Onset of self-oscillation, the value of $Q_a$ below which the model oscillates spontaneously, versus $\eta_gh^3$ when $\eta_g$ or $h$ is varied; the reference mass $m=\rho h+m_a$ follows $h$; the dotted line marks $Q_a=4.16$, and the open circle marks the operating point. (c) Transverse velocity $|w_g|$ and (d) longitudinal velocity $|u_g|$ across the gel, relative to the BM velocity, at the peaks of tones of 14, 4, and 0.75~kHz (solid), and the profiles of a single wave of the local $kh$ in a gel without inertia (Appendix~\ref{app:gel}) (dashed).}
\end{figure*}

Wherever two of the tones of 14, 4, and 0.75~kHz reach the same local $kh$, their local gains differ by 2.1~dB or less [Fig.~\ref{fig:viscosity}(a)]. The local gain is the ratio of the BM velocities with and without the negative resistance at the same place. The local wavenumber is $k(x)=-\partial_x\arg H(x,f)$, computed with the negative resistance between $x=1.1$~mm and a place 0.07~mm apical to the peak of each tone. The phase is smoothed by a Gaussian filter with a standard deviation of 0.15~mm, and $h$ is the reference thickness. The local $kh$ rises as the wave approaches the peak.

A stronger negative resistance induces spontaneous oscillation of the model. When the negative resistance is increased by about 30\% at every place, to $Q_a=3.14$, the model begins to oscillate [Figs.~\ref{fig:tuning}(a) and \ref{fig:viscosity}(b)]. A change of $\eta_g$ from 0.05 to 2.7~Pa\,s moves the threshold between 1.1 and 1.8 times the operating strength [Fig.~\ref{fig:viscosity}(b)]. The mode that becomes unstable at the threshold has no prescribed frequency or wavelength. With a more viscous gel, the unstable mode has a longer wave (Appendix~\ref{app:stability}). The gain at the CF depends strongly on $\eta_g$ [Fig.~\ref{fig:tuning}(d)].
The model oscillates at the operating strength of the negative resistance when $\eta_g$ falls below about 0.04~Pa\,s, a fifth of the reference value, or when $h$ falls below about 23~$\mu$m [Fig.~\ref{fig:viscosity}(b)].

At the peak of a tone, the gel moves as a layer bent by the BM [Figs.~\ref{fig:viscosity}(c) and \ref{fig:viscosity}(d)]. At the peaks of the tones of 14, 4, and 0.75~kHz, the unsmoothed phase gives $kh=1.17$, 0.80, and 0.45. The gel moves up and down largely as a whole, and the transverse velocity at the upper surface is 0.76--0.92 times the BM velocity [Fig.~\ref{fig:viscosity}(c)]. The longitudinal velocity grows nearly in proportion to the height, from zero at the BM to 0.3--0.5 times the BM velocity at the upper surface [Fig.~\ref{fig:viscosity}(d)].
The profiles agree with the profiles of a single wave of the local $kh$ in a gel without inertia (Appendix~\ref{app:gel}) [Figs.~\ref{fig:viscosity}(c) and \ref{fig:viscosity}(d)]. Pure bending is the limit of the single wave for small $kh$ and yields a longitudinal velocity of $kh$ times the BM velocity at the upper surface. At the peaks, the longitudinal velocity is smaller than in pure bending, and the resistance of Eq.~(\ref{eq:Rgel}) is 0.29, 0.47, and 0.73 times its thin-layer limit.

\section{Discussion}
\subsection{Why an untuned active element suffices}\label{sec:disc-untuned}
The active element need not be tuned and needs only to supply power. The negative resistance has the same quality factor at every place and no dependence on frequency. Nevertheless, the negative resistance supplies most of the gain. At 2.5~mm, the gain at the BF is 18~dB without the negative resistance and 75~dB with the negative resistance [Fig.~\ref{fig:tuning}(a)].

The added gain does not sharpen the tuning as the gain of a single oscillator would. In a single oscillator, the gain at resonance is proportional to the quality factor. A negative resistance that adds 57~dB to the gain of a single oscillator therefore raises the quality factor about 700 times. In the model, $Q_{10}$ at 2.5~mm rises only from 1.0 to 3.0 [Fig.~\ref{fig:tuning}(c)]. The $Q_{10}$ of the model thus remains of the same order as the $Q_{10}$ measured on the BM (Sec.~\ref{sec:hallmarks}). The measured $Q_{10}$ differs among experiments by a factor of about two~\cite{robles2001}. Near the operating point, the strength of the negative resistance determines the gain, not the BF or the sharpness of tuning [Figs.~\ref{fig:tuning}(a)--\ref{fig:tuning}(c)].

The confinement of the amplification to the neighborhood of the peak is a property of the wave, not of the active force. The negative resistance is local, and only its magnitude, $m\omega_n/Q_a$, follows the place--frequency map. Nevertheless, the smoothed sensitivity of the gain at the peak of a tone is largest just basal to the peak [Fig.~\ref{fig:suppression}(a)]. The power injected by the negative resistance enters mainly within about 0.5~mm of the peak [Fig.~\ref{fig:suppression}(b)]. The confinement of the amplification therefore does not require an active force that depends on frequency. The active element requires neither a delay nor a second resonance matched to each place.

The passive resistance of Eq.~(\ref{eq:cp}) acts only basal to 1~mm and apical to 8~mm. It absorbs the waves that reach the two ends of the model and suppresses the modes induced by their reflection. The net local damping is negative from 0.6 to 9.1~mm [Fig.~\ref{fig:model}(e)]. Each section between 0.6 and 9.1~mm is unstable in isolation. However, the assembled model is stable at the operating strength.

The assembled model begins to oscillate spontaneously when the negative resistance is increased by about 30\% at every place [Figs.~\ref{fig:tuning}(a) and \ref{fig:viscosity}(b)]. A Gaussian increase or decrease of the negative resistance by 0.01\%, centered at 2.55~mm with a standard deviation of 25~$\mu$m, also induces growing modes near the CF of the place (Appendix~\ref{app:stability}).

\subsection{The gel limits the gain as a viscous plate in bending}\label{sec:disc-gel}

The gel limits the gain. A sixteenfold change of the viscosity of the gel changes the gain at the CF at 2.5~mm by 75~dB, whereas the gain changes by less than 5~dB without the negative resistance (Sec.~\ref{sec:tuning}). The place where the gel acts is determined by the shortness of the wave. For long waves, the gel resists the rate of change of its curvature, as a thin sheet of viscous fluid does~\cite{perdigou2016}. The resistance of the gel therefore increases with the fourth power of the wavenumber [Eq.~(\ref{eq:Rgel})]. The gel thus acts strongly only near the peak, where the wave is short and where the negative resistance amplifies the wave.

The resistance of the gel depends on the longitudinal wavelength. The dependence distinguishes the gel from the bending of the BM across its width used by Babbs~\cite{babbs2011} and from the second-order longitudinal coupling by the TM in the model of Meaud and Grosh~\cite{meaud2010}. A viscous coupling of the same fourth order was assumed in a beam model without an explicit fluid~\cite{murakami2026}. In the present model, the fourth-order resistance follows from the flow in the layer, and its coefficient is $\tfrac43\eta_gh^3$ [Eq.~(\ref{eq:Rgel})]. The fourth-order form holds only for waves long compared with the thickness. Near the peak, $kh$ approaches unity, and the resistance falls to 0.3--0.7 times the fourth-order form [Eq.~(\ref{eq:Rgel})].

\subsection{Limitations}\label{sec:limitations}
The limitations of the model lie in its linearity and in the representation of the active element. The model is linear and omits the saturation of the force of the OHCs. The model therefore cannot address compression, two-tone suppression, or the oscillation beyond the threshold. The active force of Eq.~(\ref{eq:bm}) follows the velocity instantaneously at all frequencies, which is beyond the capacity of a hair cell with a finite response time~\cite{momi2025}. The ability of the OHC motility to follow the stimulus at high frequencies is debated~\cite{vavakou2019,vanderheijden2022,dewey2021}. The model cannot identify the source of the force and cannot show how the time course of the force changes the gain or the stability.

The negative resistance is proportional to the velocity of the BM. In the cochlea, the RL is amplified over a much broader region than the BM, although the amplification accumulates only near the peak~\cite{dewey2019}. In the model, the gel moves up and down largely as a whole [Fig.~\ref{fig:viscosity}(c)], and the difference between the RL and the BM cannot be represented. The confinement of the amplification was thus shown only for a force proportional to the velocity of the BM.

\begin{acknowledgments}
This work was supported by JSPS KAKENHI Grant Number JP26K14881.
\end{acknowledgments}

\appendix

\section{Numerical solution}
\label{app:numerics}

\subsection{Perilymph and gel}
For a stapes velocity $\hat Ue^{st}$, with $s=i\omega$ for a tone, every field contains the factor $e^{st}$, and $\partial_t$ becomes a multiplication by $s$. Along $x$ the fields are expanded in $N$ modes that satisfy the conditions at the two ends,
\begin{equation}
\begin{gathered}
p,\ p_g,\ w,\ w_g\propto\cos k_nx,\qquad u,\ u_g\propto\sin k_nx,\\
k_n=\Big(n+\frac12\Big)\frac{\pi}{L},
\end{gathered}
\label{eq:modes}
\end{equation}
with $n=0,\dots,N-1$. The pressures of each mode vanish at the apex [Eq.~(\ref{eq:bc_apex})]. No field is discretized along $z$. For each mode, the equations of the perilymph and of the gel are solved in closed form.

In the perilymph, Eq.~(\ref{eq:euler}) yields $\nabla^2p=0$.
The pressure of mode $n$ is a combination of $\cosh k_nz$ and $\sinh k_nz$ that satisfies Eqs.~(\ref{eq:bc_top}), (\ref{eq:bc_bm}), and (\ref{eq:interface}). The velocities of the stapes and of the round window enter the equations of each mode as sources. The sources arise from the boundary term at $x=0$ in the projection onto the modes. Just above the partition, the amplitude of the pressure of mode $n$ is $\hat p_n=Z^f_n(s)\,\hat w_n+S^f_n(s)\,\hat U$, where $\hat w_n$ is the amplitude of the transverse velocity of the upper surface of the gel. Just below the BM, the amplitude is $-[Z^f_n(s)\,\hat v_n+S^f_n(s)\,\hat U]$, where $\hat v_n$ is the amplitude of the BM velocity. The coefficients are
\begin{equation}
Z^f_n(s)=\frac{\rho s}{k_n}\coth k_nH,\qquad S^f_n(s)=\frac{2\rho s}{Lk_n^2}.
\label{eq:zfluid}
\end{equation}
The perilymph of each scala thus loads the surface that it touches as a mass $\rho\coth(k_nH)/k_n$ per unit area. For waves long compared with $H$, the mass of the two scalae is $2\rho/(k_n^2H)$, as in a one-dimensional transmission-line model. For waves short compared with $H$, the mass of the two scalae is $2\rho/k_n$.

In the gel, Eq.~(\ref{eq:stokes}) is solved with a stream function $\psi$, with $u_g=\partial_z\psi$ and $w_g=-\partial_x\psi$. For mode $n$, $\psi$ is a combination of $\cosh k_nz$, $\sinh k_nz$, $\cosh K_nz$, and $\sinh K_nz$, with $K_n^2=k_n^2+\rho s/\eta_g$. The four constants are fixed by Eqs.~(\ref{eq:bc_bm}) and (\ref{eq:interface}). Without the pressure on the upper surface, the amplitude of the pressure of the gel on the BM is $Z^g(k_n,s)\,\hat v_n$, with
\begin{equation}
\begin{aligned}
Z^g(k,s)&=\frac{\rho s}{k}\,\frac{N_g}{D_g},\\
N_g&=4k^3K\tanh Kh-\Lambda^2\tanh kh,\\
D_g&=\frac{4k^2\Lambda}{\cosh kh\,\cosh Kh}-4k^4-\Lambda^2\\
&\quad+\frac{k}{K}\,\big(4k^2K^2+\Lambda^2\big)\tanh kh\,\tanh Kh,
\end{aligned}
\label{eq:zgel}
\end{equation}
where $K^2=k^2+\rho s/\eta_g$, ${\rm Re}\,K>0$, and $\Lambda=K^2+k^2$. Without the inertia of the gel, $Z^g$ reduces to the resistance $R(k)$ of Eq.~(\ref{eq:Rgel}) (Appendix~\ref{app:gel}).

The pressure $\hat p_n$ on the upper surface also deforms the gel. The amplitude $\hat p_{g,n}$ of the pressure of the gel on the BM and the amplitude $\hat w_n$ of the transverse velocity of the upper surface are linear in $\hat v_n$ and $\hat p_n$,
\begin{equation}
\begin{aligned}
\hat p_{g,n}&=Z^g(k_n,s)\,\hat v_n+T(k_n,s)\,\hat p_n,\\
\hat w_n&=T(k_n,s)\,\hat v_n-Y(k_n,s)\,\hat p_n .
\end{aligned}
\label{eq:gel2port}
\end{equation}
The same coefficient $T$ appears in both relations, by the reciprocal theorem of Stokes flow. The coefficients $T$ and $Y$ are obtained for each mode from the four linear conditions on the constants of $\psi$. For waves long compared with the thickness of the gel, $T\to1$ and $Y\to0$: the gel moves with the BM and transmits the pressure on its upper surface unchanged. At $kh=0.45$, 0.80, and 1.17, the values at the peaks of the tones of 0.75, 4, and 14~kHz, $|T|$ is 0.92, 0.84, and 0.77. With $\hat p_n=Z^f_n\hat w_n+S^f_n\hat U$, the pressure of the gel on the BM becomes
\begin{equation}
\begin{aligned}
\hat p_{g,n}&=\big[Z^g(k_n,s)+G_nT_nZ^f_n(s)\big]\hat v_n+G_nS^f_n(s)\,\hat U,\\
G_n&=\frac{T_n}{1+Y_nZ^f_n(s)},
\end{aligned}
\label{eq:pgel}
\end{equation}
where $T_n=T(k_n,s)$ and $Y_n=Y(k_n,s)$.

\subsection{Basilar membrane}
\label{sec:coupling}
The BM velocity is $v(x)=\sum_n\hat v_n\cos k_nx$, and Eq.~(\ref{eq:bm}) is imposed at the $N$ points $x_i=(i+\tfrac12)L/N$:
\begin{multline}
\sum_{n}\Big[\frac{m\omega_i^2}{s}+\gamma_i+(1+G_nT_n)Z^f_n(s)+Z^g(k_n,s)\Big]\\
\times\cos(k_nx_i)\,\hat v_n
=-\hat U\sum_{n}(1+G_n)\,S^f_n(s)\cos(k_nx_i),
\label{eq:bmdisc}
\end{multline}
where $\omega_i=\omega_n(x_i)$ and $\gamma_i=m[\mu_p(x_i)-\mu_a(x_i)]$. For $T=1$ and $Y=0$, Eq.~(\ref{eq:bmdisc}) is the equation of a partition loaded by the pressure difference of the perilymph, $2Z^f_n\hat v_n+2S^f_n\hat U$, and by the gel. Equation~(\ref{eq:bmdisc}) is a dense linear system for the $N$ amplitudes $\hat v_n$, with matrix $M(s)$, and the system is solved by LU decomposition at each frequency. The calculations use $N=500$ and 600 frequencies spaced logarithmically from 0.1 to 80~kHz. The BF and the gain at the BF are obtained from a parabola through the three points around the maximum of $|H|$ on a logarithmic frequency axis, and the bandwidth for $Q_{10}$ by linear interpolation.

The sensitivity $K$ of Eq.~(\ref{eq:sens}) follows from Eq.~(\ref{eq:bmdisc}). A change of $\mu_a(x_i)$ by a fraction $\varepsilon_i$ changes $\gamma_i$ by $-m\mu_a(x_i)\varepsilon_i$. To first order, the BM velocity at the peak changes by
\begin{equation}
\delta v(x_p)=\sum_i a_i\,m\mu_a(x_i)\,v(x_i)\,\varepsilon_i,\qquad M^{\mathsf T}\bm{a}=\bm{c}_p,
\label{eq:adjoint}
\end{equation}
where $\bm{c}_p$ has the components $\cos k_nx_p$. The vector $\bm{a}$ is the solution of the adjoint system, one for each tone. The sensitivity at $x_i$ is $K(x_i)={\rm Re}[a_im\mu_a(x_i)v(x_i)/v(x_p)]/\Delta x$, with $\Delta x=L/N$. The unsmoothed $K$ oscillates in sign along the cochlea with a period of half the local wavelength, because a change of the negative resistance over a distance shorter than the wavelength scatters the wave. Figure~\ref{fig:suppression}(a) therefore shows $K$ smoothed by a Gaussian filter with a standard deviation of 0.2~mm.

\subsection{Stability}\label{app:stability}
The free motions of the model have the time dependence $e^{st}$ with $\det M(s)=0$. The model is stable when no root $s$ lies in the right half of the complex plane. The modes with ${\rm Re}\,s>0$ are counted by the argument principle. The matrix $M_0(s)$ belongs to the model without the negative resistance. The model without the negative resistance only dissipates and has no mode in the right half-plane. The function $F(s)=\det M(s)/\det M_0(s)$ tends to 1 for $s\to0$ and for $|s|\to\infty$, so that half the number of modes with ${\rm Re}\,s>0$ is
\begin{equation}
n_u=-\frac{1}{2\pi}\Big[\arg F(i\omega)\Big]_{\omega=0}^{\omega=\infty}.
\label{eq:nyquist}
\end{equation}
The phase of $F$ is followed along the frequency axis from $10^{-3}$ to $10^{9}$~Hz, on 2400 points spaced logarithmically, and intervals are halved until the phase changes by less than 0.35~rad between neighbors. An onset of self-oscillation is bracketed by bisection on the parameter in question. Two close modes can hide a full turn of the phase between neighbors. At the reference parameters, the onset was therefore confirmed by following the two roots near 40~kHz, whose growth rates change sign between $Q_a=3.143$ and 3.144 for $N=500$ and 1000.

The apical part of the passive resistance of Eq.~(\ref{eq:cp}) is required.
Without the apical part, the model is unstable for every tested $Q_a$, from 4.16 to 10. For $Q_a=4.16$, the located unstable modes have frequencies of 0.09--0.37~kHz and lie beyond 10~mm. The basal part widens the margin of stability. Without the basal part, the model is stable for $Q_a=4.16$ and begins to oscillate when the negative resistance exceeds the operating value by 16\%, instead of 32\%.

The modes that become unstable at the onsets of Fig.~\ref{fig:viscosity}(b) were located as roots of $\det M(s)=0$. At the reference parameters, two modes with nearly equal frequencies, 39.7 and 39.9~kHz, are unstable just beyond the onset, at $Q_a=3.141$. The BM velocity of each mode is a wave packet centered 1.37~mm from the stapes, near the end of the basal passive resistance. At the center, $kh$ is 1.9. For a steady oscillation with the shape and the frequency of each mode, the gel absorbs 99.9\% of the power that the negative resistance injects, and the passive resistance at the two ends absorbs less than 0.1\%. With $\eta_g=0.4$, 0.8, 1.35, and 2.7~Pa\,s, the mode at the onset is centered between 1.34 and 1.39~mm, with $kh=1.4$, 1.1, 1.0, and 0.8 and with frequencies of 35.9, 32.3, 30.2, and 27.1~kHz. The threshold is not a function of $\eta_gh^3$ alone [Fig.~\ref{fig:viscosity}(b)]. In Fig.~\ref{fig:viscosity}(b), the reference mass $m=\rho h+m_a$ follows $h$. With $m$ held fixed, the thresholds along $h$ change by 5\% or less.

For the local change of Sec.~\ref{sec:disc-untuned}, $\mu_a(x)$ was multiplied by $1+\varepsilon_0\exp[-(x-x_0)^2/(2\sigma^2)]$, with $x_0=2.55$~mm and $\sigma=25$~$\mu$m. With $\varepsilon_0=10^{-4}$, $n_u=3$, and the three pairs of modes lie at 18.4, 19.5, and 20.5~kHz; with $\varepsilon_0=-10^{-4}$, $n_u=2$; with $|\varepsilon_0|=5\times10^{-5}$, $n_u=0$. With $N=1000$, the counts for $\varepsilon_0=\pm10^{-4}$ are the same. With $\sigma=75$, 100, 200, and 400~$\mu$m, $n_u=0$ for $\varepsilon_0=10^{-2}$.

\subsection{Convergence}
The number of modes $N$ is the only discretization of the model. With $N=1000$ and with $N=2000$, the CFs at 1.5, 2.5, 5.5, and 8.6~mm change by 0.01\% or less and the gains at the CF by 0.01~dB or less. With $N=1000$, the model remains stable.
The solver is written in Python with NumPy; a response at 600 frequencies requires about 1~s and a count of the unstable modes about 8~s on eight cores.

\section{Resistance of the gel layer}
\label{app:gel}

The present appendix derives Eq.~(\ref{eq:Rgel}). The gel layer $0<z<h$ is considered with a BM velocity $w(x,0,t)=Ve^{i(kx+\omega t)}$ at its lower surface and with no traction on its upper surface [Eqs.~(\ref{eq:bc_bm}) and (\ref{eq:interface}) with $p=0$]. The subscript $g$ is omitted in the present appendix. The inertia of the gel is omitted in the derivation, so that the flow obeys the Stokes equations $\nabla p=\eta_g\nabla^2\bm{u}$, $\nabla\cdot\bm{u}=0$. The ratio $\rho\omega h^2/\eta_g$ is 0.2 at 4~kHz and 0.8 at 14~kHz. The model retains the inertia [Eq.~(\ref{eq:zgel})]. With the inertia, the gel adds a mass to the BM. The mass equals $\rho h$ per unit area for long waves and decreases as the wave shortens. At the peaks of the tones of 14, 4, and 0.75~kHz, the mass is 0.92, 0.96, and 0.99 times $\rho h$, and the resistance differs from $R(k)$ by less than 1\%. With a stream function, $u=\partial_z\psi$, $w=-\partial_x\psi$, and $\nabla^4\psi=0$,
\begin{equation}
\psi=\big[(a+bz)\cosh kz+(c+dz)\sinh kz\big]e^{ikx},
\label{eq:psi}
\end{equation}
where the common factor $e^{i\omega t}$ is omitted, and the pressure follows from the $x$ component, $ikp=\eta_g(\partial_z^3-k^2\partial_z)\psi$. The four constants are fixed by the no-slip condition and the BM velocity at $z=0$, $u=0$ and $w=V$, and by the vanishing shear and normal stresses at $z=h$, $\eta_g(\partial_zu+\partial_xw)=0$ and $-p+2\eta_g\partial_zw=0$. At $z=0$, the no-slip condition and the incompressibility give $\partial_zw=-\partial_xu=0$, so that the normal stress on the BM equals $-p$. The normal stress on the BM is then $-p+2\eta_g\partial_zw=-R(k)V$ at $z=0$, with $R(k)$ of Eq.~(\ref{eq:Rgel}). The expansion of $R(k)$ for small $q=kh$ is
\begin{equation}
\frac{R}{\eta_gk}=\frac43q^3-\frac{12}{5}q^5+O(q^7),
\label{eq:Rseries}
\end{equation}
and $R/\eta_gk\to2$ for $q\to\infty$; $R$ is 0.93, 0.78, 0.61, and 0.36 times the thin-layer limit $\tfrac43\eta_gh^3k^4$ at $kh=0.2$, 0.4, 0.6, and 1.0, and 0.89 times $2\eta_gk$ at $kh=3$.

\bibliography{references}

\begin{thebibliography}{48}%
\makeatletter
\providecommand \@ifxundefined [1]{%
 \@ifx{#1\undefined}
}%
\providecommand \@ifnum [1]{%
 \ifnum #1\expandafter \@firstoftwo
 \else \expandafter \@secondoftwo
 \fi
}%
\providecommand \@ifx [1]{%
 \ifx #1\expandafter \@firstoftwo
 \else \expandafter \@secondoftwo
 \fi
}%
\providecommand \natexlab [1]{#1}%
\providecommand \enquote  [1]{``#1''}%
\providecommand \bibnamefont  [1]{#1}%
\providecommand \bibfnamefont [1]{#1}%
\providecommand \citenamefont [1]{#1}%
\providecommand \href@noop [0]{\@secondoftwo}%
\providecommand \href [0]{\begingroup \@sanitize@url \@href}%
\providecommand \@href[1]{\@@startlink{#1}\@@href}%
\providecommand \@@href[1]{\endgroup#1\@@endlink}%
\providecommand \@sanitize@url [0]{\catcode `\\12\catcode `\$12\catcode
  `\&12\catcode `\#12\catcode `\^12\catcode `\_12\catcode `\%12\relax}%
\providecommand \@@startlink[1]{}%
\providecommand \@@endlink[0]{}%
\providecommand \url  [0]{\begingroup\@sanitize@url \@url }%
\providecommand \@url [1]{\endgroup\@href {#1}{\urlprefix }}%
\providecommand \urlprefix  [0]{URL }%
\providecommand \Eprint [0]{\href }%
\providecommand \doibase [0]{https://doi.org/}%
\providecommand \selectlanguage [0]{\@gobble}%
\providecommand \bibinfo  [0]{\@secondoftwo}%
\providecommand \bibfield  [0]{\@secondoftwo}%
\providecommand \translation [1]{[#1]}%
\providecommand \BibitemOpen [0]{}%
\providecommand \bibitemStop [0]{}%
\providecommand \bibitemNoStop [0]{.\EOS\space}%
\providecommand \EOS [0]{\spacefactor3000\relax}%
\providecommand \BibitemShut  [1]{\csname bibitem#1\endcsname}%
\let\auto@bib@innerbib\@empty
\bibitem [{\citenamefont {Robles}\ and\ \citenamefont
  {Ruggero}(2001)}]{robles2001}%
  \BibitemOpen
  \bibfield  {author} {\bibinfo {author} {\bibfnamefont {L.}~\bibnamefont
  {Robles}}\ and\ \bibinfo {author} {\bibfnamefont {M.~A.}\ \bibnamefont
  {Ruggero}},\ }\bibfield  {title} {\bibinfo {title} {Mechanics of the
  mammalian cochlea},\ }\href {https://doi.org/10.1152/physrev.2001.81.3.1305}
  {\bibfield  {journal} {\bibinfo  {journal} {Physiol. Rev.}\ }\textbf
  {\bibinfo {volume} {81}},\ \bibinfo {pages} {1305} (\bibinfo {year}
  {2001})}\BibitemShut {NoStop}%
\bibitem [{\citenamefont {Overstreet}\ \emph {et~al.}(2002)\citenamefont
  {Overstreet}, \citenamefont {Temchin},\ and\ \citenamefont
  {Ruggero}}]{overstreet2002}%
  \BibitemOpen
  \bibfield  {author} {\bibinfo {author} {\bibfnamefont {E.~H.}\ \bibnamefont
  {Overstreet}}, \bibinfo {author} {\bibfnamefont {A.~N.}\ \bibnamefont
  {Temchin}},\ and\ \bibinfo {author} {\bibfnamefont {M.~A.}\ \bibnamefont
  {Ruggero}},\ }\bibfield  {title} {\bibinfo {title} {Basilar membrane
  vibrations near the round window of the gerbil cochlea},\ }\href
  {https://doi.org/10.1007/s101620020023} {\bibfield  {journal} {\bibinfo
  {journal} {J. Assoc. Res. Otolaryngol.}\ }\textbf {\bibinfo {volume} {3}},\
  \bibinfo {pages} {351} (\bibinfo {year} {2002})}\BibitemShut {NoStop}%
\bibitem [{\citenamefont {Gold}(1948)}]{gold1948}%
  \BibitemOpen
  \bibfield  {author} {\bibinfo {author} {\bibfnamefont {T.}~\bibnamefont
  {Gold}},\ }\bibfield  {title} {\bibinfo {title} {Hearing. {II}. {T}he
  physical basis of the action of the cochlea},\ }\href
  {https://doi.org/10.1098/rspb.1948.0025} {\bibfield  {journal} {\bibinfo
  {journal} {Proc. R. Soc. Lond. B}\ }\textbf {\bibinfo {volume} {135}},\
  \bibinfo {pages} {492} (\bibinfo {year} {1948})}\BibitemShut {NoStop}%
\bibitem [{\citenamefont {Kemp}(1978)}]{kemp1978}%
  \BibitemOpen
  \bibfield  {author} {\bibinfo {author} {\bibfnamefont {D.~T.}\ \bibnamefont
  {Kemp}},\ }\bibfield  {title} {\bibinfo {title} {Stimulated acoustic
  emissions from within the human auditory system},\ }\href
  {https://doi.org/10.1121/1.382104} {\bibfield  {journal} {\bibinfo  {journal}
  {J. Acoust. Soc. Am.}\ }\textbf {\bibinfo {volume} {64}},\ \bibinfo {pages}
  {1386} (\bibinfo {year} {1978})}\BibitemShut {NoStop}%
\bibitem [{\citenamefont {Shera}(2003)}]{shera2003}%
  \BibitemOpen
  \bibfield  {author} {\bibinfo {author} {\bibfnamefont {C.~A.}\ \bibnamefont
  {Shera}},\ }\bibfield  {title} {\bibinfo {title} {Mammalian spontaneous
  otoacoustic emissions are amplitude-stabilized cochlear standing waves},\
  }\href {https://doi.org/10.1121/1.1575750} {\bibfield  {journal} {\bibinfo
  {journal} {J. Acoust. Soc. Am.}\ }\textbf {\bibinfo {volume} {114}},\
  \bibinfo {pages} {244} (\bibinfo {year} {2003})}\BibitemShut {NoStop}%
\bibitem [{\citenamefont {Brownell}\ \emph {et~al.}(1985)\citenamefont
  {Brownell}, \citenamefont {Bader}, \citenamefont {Bertrand},\ and\
  \citenamefont {de~Ribaupierre}}]{brownell1985}%
  \BibitemOpen
  \bibfield  {author} {\bibinfo {author} {\bibfnamefont {W.~E.}\ \bibnamefont
  {Brownell}}, \bibinfo {author} {\bibfnamefont {C.~R.}\ \bibnamefont {Bader}},
  \bibinfo {author} {\bibfnamefont {D.}~\bibnamefont {Bertrand}},\ and\
  \bibinfo {author} {\bibfnamefont {Y.}~\bibnamefont {de~Ribaupierre}},\
  }\bibfield  {title} {\bibinfo {title} {Evoked mechanical responses of
  isolated cochlear outer hair cells},\ }\href
  {https://doi.org/10.1126/science.3966153} {\bibfield  {journal} {\bibinfo
  {journal} {Science}\ }\textbf {\bibinfo {volume} {227}},\ \bibinfo {pages}
  {194} (\bibinfo {year} {1985})}\BibitemShut {NoStop}%
\bibitem [{\citenamefont {Ashmore}(1987)}]{ashmore1987}%
  \BibitemOpen
  \bibfield  {author} {\bibinfo {author} {\bibfnamefont {J.~F.}\ \bibnamefont
  {Ashmore}},\ }\bibfield  {title} {\bibinfo {title} {A fast motile response in
  guinea-pig outer hair cells: the cellular basis of the cochlear amplifier},\
  }\href {https://doi.org/10.1113/jphysiol.1987.sp016617} {\bibfield  {journal}
  {\bibinfo  {journal} {J. Physiol.}\ }\textbf {\bibinfo {volume} {388}},\
  \bibinfo {pages} {323} (\bibinfo {year} {1987})}\BibitemShut {NoStop}%
\bibitem [{\citenamefont {Hudspeth}(2008)}]{hudspeth2008}%
  \BibitemOpen
  \bibfield  {author} {\bibinfo {author} {\bibfnamefont {A.~J.}\ \bibnamefont
  {Hudspeth}},\ }\bibfield  {title} {\bibinfo {title} {Making an effort to
  listen: Mechanical amplification in the ear},\ }\href
  {https://doi.org/10.1016/j.neuron.2008.07.012} {\bibfield  {journal}
  {\bibinfo  {journal} {Neuron}\ }\textbf {\bibinfo {volume} {59}},\ \bibinfo
  {pages} {530} (\bibinfo {year} {2008})}\BibitemShut {NoStop}%
\bibitem [{\citenamefont {Rabbitt}(2020)}]{rabbitt2020}%
  \BibitemOpen
  \bibfield  {author} {\bibinfo {author} {\bibfnamefont {R.~D.}\ \bibnamefont
  {Rabbitt}},\ }\bibfield  {title} {\bibinfo {title} {The cochlear outer hair
  cell speed paradox},\ }\href {https://doi.org/10.1073/pnas.2003838117}
  {\bibfield  {journal} {\bibinfo  {journal} {Proc. Natl. Acad. Sci. U.S.A.}\
  }\textbf {\bibinfo {volume} {117}},\ \bibinfo {pages} {21880} (\bibinfo
  {year} {2020})}\BibitemShut {NoStop}%
\bibitem [{\citenamefont {Puria}\ \emph {et~al.}(2025)\citenamefont {Puria},
  \citenamefont {Cho},\ and\ \citenamefont {Guinan}}]{puria2025}%
  \BibitemOpen
  \bibfield  {author} {\bibinfo {author} {\bibfnamefont {S.}~\bibnamefont
  {Puria}}, \bibinfo {author} {\bibfnamefont {N.~H.}\ \bibnamefont {Cho}},\
  and\ \bibinfo {author} {\bibfnamefont {J.~J.}\ \bibnamefont {Guinan}},\
  }\bibfield  {title} {\bibinfo {title} {In vivo evidence of outer hair cell
  length changes and their role in high-frequency cochlear mechanics},\ }\href
  {https://doi.org/10.3389/fauot.2025.1617134} {\bibfield  {journal} {\bibinfo
  {journal} {Front. Audiol. Otol.}\ }\textbf {\bibinfo {volume} {3}},\ \bibinfo
  {pages} {1617134} (\bibinfo {year} {2025})}\BibitemShut {NoStop}%
\bibitem [{\citenamefont {de~Boer}(1983)}]{deboer1983}%
  \BibitemOpen
  \bibfield  {author} {\bibinfo {author} {\bibfnamefont {E.}~\bibnamefont
  {de~Boer}},\ }\bibfield  {title} {\bibinfo {title} {On active and passive
  cochlear models---toward a generalized analysis},\ }\href
  {https://doi.org/10.1121/1.389003} {\bibfield  {journal} {\bibinfo  {journal}
  {J. Acoust. Soc. Am.}\ }\textbf {\bibinfo {volume} {73}},\ \bibinfo {pages}
  {574} (\bibinfo {year} {1983})}\BibitemShut {NoStop}%
\bibitem [{\citenamefont {Neely}\ and\ \citenamefont {Kim}(1986)}]{neely1986}%
  \BibitemOpen
  \bibfield  {author} {\bibinfo {author} {\bibfnamefont {S.~T.}\ \bibnamefont
  {Neely}}\ and\ \bibinfo {author} {\bibfnamefont {D.~O.}\ \bibnamefont
  {Kim}},\ }\bibfield  {title} {\bibinfo {title} {A model for active elements
  in cochlear biomechanics},\ }\href {https://doi.org/10.1121/1.393674}
  {\bibfield  {journal} {\bibinfo  {journal} {J. Acoust. Soc. Am.}\ }\textbf
  {\bibinfo {volume} {79}},\ \bibinfo {pages} {1472} (\bibinfo {year}
  {1986})}\BibitemShut {NoStop}%
\bibitem [{\citenamefont {Zweig}(1991)}]{zweig1991}%
  \BibitemOpen
  \bibfield  {author} {\bibinfo {author} {\bibfnamefont {G.}~\bibnamefont
  {Zweig}},\ }\bibfield  {title} {\bibinfo {title} {Finding the impedance of
  the organ of {C}orti},\ }\href {https://doi.org/10.1121/1.400653} {\bibfield
  {journal} {\bibinfo  {journal} {J. Acoust. Soc. Am.}\ }\textbf {\bibinfo
  {volume} {89}},\ \bibinfo {pages} {1229} (\bibinfo {year}
  {1991})}\BibitemShut {NoStop}%
\bibitem [{\citenamefont {Zweig}(2015)}]{zweig2015}%
  \BibitemOpen
  \bibfield  {author} {\bibinfo {author} {\bibfnamefont {G.}~\bibnamefont
  {Zweig}},\ }\bibfield  {title} {\bibinfo {title} {Linear cochlear
  mechanics},\ }\href {https://doi.org/10.1121/1.4922326} {\bibfield  {journal}
  {\bibinfo  {journal} {J. Acoust. Soc. Am.}\ }\textbf {\bibinfo {volume}
  {138}},\ \bibinfo {pages} {1102} (\bibinfo {year} {2015})}\BibitemShut
  {NoStop}%
\bibitem [{\citenamefont {Egu{\'i}luz}\ \emph {et~al.}(2000)\citenamefont
  {Egu{\'i}luz}, \citenamefont {Ospeck}, \citenamefont {Choe}, \citenamefont
  {Hudspeth},\ and\ \citenamefont {Magnasco}}]{eguiluz2000}%
  \BibitemOpen
  \bibfield  {author} {\bibinfo {author} {\bibfnamefont {V.~M.}\ \bibnamefont
  {Egu{\'i}luz}}, \bibinfo {author} {\bibfnamefont {M.}~\bibnamefont {Ospeck}},
  \bibinfo {author} {\bibfnamefont {Y.}~\bibnamefont {Choe}}, \bibinfo {author}
  {\bibfnamefont {A.~J.}\ \bibnamefont {Hudspeth}},\ and\ \bibinfo {author}
  {\bibfnamefont {M.~O.}\ \bibnamefont {Magnasco}},\ }\bibfield  {title}
  {\bibinfo {title} {Essential nonlinearities in hearing},\ }\href
  {https://doi.org/10.1103/PhysRevLett.84.5232} {\bibfield  {journal} {\bibinfo
   {journal} {Phys. Rev. Lett.}\ }\textbf {\bibinfo {volume} {84}},\ \bibinfo
  {pages} {5232} (\bibinfo {year} {2000})}\BibitemShut {NoStop}%
\bibitem [{\citenamefont {Camalet}\ \emph {et~al.}(2000)\citenamefont
  {Camalet}, \citenamefont {Duke}, \citenamefont {J{\"u}licher},\ and\
  \citenamefont {Prost}}]{camalet2000}%
  \BibitemOpen
  \bibfield  {author} {\bibinfo {author} {\bibfnamefont {S.}~\bibnamefont
  {Camalet}}, \bibinfo {author} {\bibfnamefont {T.}~\bibnamefont {Duke}},
  \bibinfo {author} {\bibfnamefont {F.}~\bibnamefont {J{\"u}licher}},\ and\
  \bibinfo {author} {\bibfnamefont {J.}~\bibnamefont {Prost}},\ }\bibfield
  {title} {\bibinfo {title} {Auditory sensitivity provided by self-tuned
  critical oscillations of hair cells},\ }\href
  {https://doi.org/10.1073/pnas.97.7.3183} {\bibfield  {journal} {\bibinfo
  {journal} {Proc. Natl. Acad. Sci. USA}\ }\textbf {\bibinfo {volume} {97}},\
  \bibinfo {pages} {3183} (\bibinfo {year} {2000})}\BibitemShut {NoStop}%
\bibitem [{\citenamefont {Hudspeth}\ \emph {et~al.}(2010)\citenamefont
  {Hudspeth}, \citenamefont {J{\"u}licher},\ and\ \citenamefont
  {Martin}}]{hudspeth2010}%
  \BibitemOpen
  \bibfield  {author} {\bibinfo {author} {\bibfnamefont {A.~J.}\ \bibnamefont
  {Hudspeth}}, \bibinfo {author} {\bibfnamefont {F.}~\bibnamefont
  {J{\"u}licher}},\ and\ \bibinfo {author} {\bibfnamefont {P.}~\bibnamefont
  {Martin}},\ }\bibfield  {title} {\bibinfo {title} {A critique of the critical
  cochlea: {H}opf---a bifurcation---is better than none},\ }\href
  {https://doi.org/10.1152/jn.00437.2010} {\bibfield  {journal} {\bibinfo
  {journal} {J. Neurophysiol.}\ }\textbf {\bibinfo {volume} {104}},\ \bibinfo
  {pages} {1219} (\bibinfo {year} {2010})}\BibitemShut {NoStop}%
\bibitem [{\citenamefont {Duke}\ and\ \citenamefont
  {J{\"u}licher}(2003)}]{duke2003}%
  \BibitemOpen
  \bibfield  {author} {\bibinfo {author} {\bibfnamefont {T.}~\bibnamefont
  {Duke}}\ and\ \bibinfo {author} {\bibfnamefont {F.}~\bibnamefont
  {J{\"u}licher}},\ }\bibfield  {title} {\bibinfo {title} {Active traveling
  wave in the cochlea},\ }\href {https://doi.org/10.1103/PhysRevLett.90.158101}
  {\bibfield  {journal} {\bibinfo  {journal} {Phys. Rev. Lett.}\ }\textbf
  {\bibinfo {volume} {90}},\ \bibinfo {pages} {158101} (\bibinfo {year}
  {2003})}\BibitemShut {NoStop}%
\bibitem [{\citenamefont {Magnasco}(2003)}]{magnasco2003}%
  \BibitemOpen
  \bibfield  {author} {\bibinfo {author} {\bibfnamefont {M.~O.}\ \bibnamefont
  {Magnasco}},\ }\bibfield  {title} {\bibinfo {title} {A wave traveling over a
  {H}opf instability shapes the cochlear tuning curve},\ }\href
  {https://doi.org/10.1103/PhysRevLett.90.058101} {\bibfield  {journal}
  {\bibinfo  {journal} {Phys. Rev. Lett.}\ }\textbf {\bibinfo {volume} {90}},\
  \bibinfo {pages} {058101} (\bibinfo {year} {2003})}\BibitemShut {NoStop}%
\bibitem [{\citenamefont {Kern}\ and\ \citenamefont {Stoop}(2003)}]{kern2003}%
  \BibitemOpen
  \bibfield  {author} {\bibinfo {author} {\bibfnamefont {A.}~\bibnamefont
  {Kern}}\ and\ \bibinfo {author} {\bibfnamefont {R.}~\bibnamefont {Stoop}},\
  }\bibfield  {title} {\bibinfo {title} {Essential role of couplings between
  hearing nonlinearities},\ }\href
  {https://doi.org/10.1103/PhysRevLett.91.128101} {\bibfield  {journal}
  {\bibinfo  {journal} {Phys. Rev. Lett.}\ }\textbf {\bibinfo {volume} {91}},\
  \bibinfo {pages} {128101} (\bibinfo {year} {2003})}\BibitemShut {NoStop}%
\bibitem [{\citenamefont {Momi}\ \emph {et~al.}(2025)\citenamefont {Momi},
  \citenamefont {Abbott}, \citenamefont {Rubinfien}, \citenamefont {Machta},\
  and\ \citenamefont {Graf}}]{momi2025}%
  \BibitemOpen
  \bibfield  {author} {\bibinfo {author} {\bibfnamefont {A.~S.}\ \bibnamefont
  {Momi}}, \bibinfo {author} {\bibfnamefont {M.~C.}\ \bibnamefont {Abbott}},
  \bibinfo {author} {\bibfnamefont {J.}~\bibnamefont {Rubinfien}}, \bibinfo
  {author} {\bibfnamefont {B.~B.}\ \bibnamefont {Machta}},\ and\ \bibinfo
  {author} {\bibfnamefont {I.~R.}\ \bibnamefont {Graf}},\ }\bibfield  {title}
  {\bibinfo {title} {Hair cells in the cochlea must tune resonant modes to the
  edge of instability without destabilizing collective modes},\ }\href
  {https://doi.org/10.1103/PRXLife.3.013001} {\bibfield  {journal} {\bibinfo
  {journal} {PRX Life}\ }\textbf {\bibinfo {volume} {3}},\ \bibinfo {pages}
  {013001} (\bibinfo {year} {2025})}\BibitemShut {NoStop}%
\bibitem [{\citenamefont {Sisto}\ \emph {et~al.}(2021)\citenamefont {Sisto},
  \citenamefont {Belardinelli},\ and\ \citenamefont {Moleti}}]{sisto2021}%
  \BibitemOpen
  \bibfield  {author} {\bibinfo {author} {\bibfnamefont {R.}~\bibnamefont
  {Sisto}}, \bibinfo {author} {\bibfnamefont {D.}~\bibnamefont
  {Belardinelli}},\ and\ \bibinfo {author} {\bibfnamefont {A.}~\bibnamefont
  {Moleti}},\ }\bibfield  {title} {\bibinfo {title} {Fluid focusing and
  viscosity allow high gain and stability of the cochlear response},\ }\href
  {https://doi.org/10.1121/10.0008940} {\bibfield  {journal} {\bibinfo
  {journal} {J. Acoust. Soc. Am.}\ }\textbf {\bibinfo {volume} {150}},\
  \bibinfo {pages} {4283} (\bibinfo {year} {2021})}\BibitemShut {NoStop}%
\bibitem [{\citenamefont {Prodanovic}\ \emph {et~al.}(2019)\citenamefont
  {Prodanovic}, \citenamefont {Gracewski},\ and\ \citenamefont
  {Nam}}]{prodanovic2019}%
  \BibitemOpen
  \bibfield  {author} {\bibinfo {author} {\bibfnamefont {S.}~\bibnamefont
  {Prodanovic}}, \bibinfo {author} {\bibfnamefont {S.~M.}\ \bibnamefont
  {Gracewski}},\ and\ \bibinfo {author} {\bibfnamefont {J.-H.}\ \bibnamefont
  {Nam}},\ }\bibfield  {title} {\bibinfo {title} {Power dissipation in the
  cochlea can enhance frequency selectivity},\ }\href
  {https://doi.org/10.1016/j.bpj.2019.02.022} {\bibfield  {journal} {\bibinfo
  {journal} {Biophys. J.}\ }\textbf {\bibinfo {volume} {116}},\ \bibinfo
  {pages} {1362} (\bibinfo {year} {2019})}\BibitemShut {NoStop}%
\bibitem [{\citenamefont {Ghaffari}\ \emph {et~al.}(2007)\citenamefont
  {Ghaffari}, \citenamefont {Aranyosi},\ and\ \citenamefont
  {Freeman}}]{ghaffari2007}%
  \BibitemOpen
  \bibfield  {author} {\bibinfo {author} {\bibfnamefont {R.}~\bibnamefont
  {Ghaffari}}, \bibinfo {author} {\bibfnamefont {A.~J.}\ \bibnamefont
  {Aranyosi}},\ and\ \bibinfo {author} {\bibfnamefont {D.~M.}\ \bibnamefont
  {Freeman}},\ }\bibfield  {title} {\bibinfo {title} {Longitudinally
  propagating traveling waves of the mammalian tectorial membrane},\ }\href
  {https://doi.org/10.1073/pnas.0703665104} {\bibfield  {journal} {\bibinfo
  {journal} {Proc. Natl. Acad. Sci. U.S.A.}\ }\textbf {\bibinfo {volume}
  {104}},\ \bibinfo {pages} {16510} (\bibinfo {year} {2007})}\BibitemShut
  {NoStop}%
\bibitem [{\citenamefont {Meaud}\ and\ \citenamefont
  {Grosh}(2010)}]{meaud2010}%
  \BibitemOpen
  \bibfield  {author} {\bibinfo {author} {\bibfnamefont {J.}~\bibnamefont
  {Meaud}}\ and\ \bibinfo {author} {\bibfnamefont {K.}~\bibnamefont {Grosh}},\
  }\bibfield  {title} {\bibinfo {title} {The effect of tectorial membrane and
  basilar membrane longitudinal coupling in cochlear mechanics},\ }\href
  {https://doi.org/10.1121/1.3290995} {\bibfield  {journal} {\bibinfo
  {journal} {J. Acoust. Soc. Am.}\ }\textbf {\bibinfo {volume} {127}},\
  \bibinfo {pages} {1411} (\bibinfo {year} {2010})}\BibitemShut {NoStop}%
\bibitem [{\citenamefont {Russell}\ \emph {et~al.}(2007)\citenamefont
  {Russell}, \citenamefont {Legan}, \citenamefont {Lukashkina}, \citenamefont
  {Lukashkin}, \citenamefont {Goodyear},\ and\ \citenamefont
  {Richardson}}]{russell2007}%
  \BibitemOpen
  \bibfield  {author} {\bibinfo {author} {\bibfnamefont {I.~J.}\ \bibnamefont
  {Russell}}, \bibinfo {author} {\bibfnamefont {P.~K.}\ \bibnamefont {Legan}},
  \bibinfo {author} {\bibfnamefont {V.~A.}\ \bibnamefont {Lukashkina}},
  \bibinfo {author} {\bibfnamefont {A.~N.}\ \bibnamefont {Lukashkin}}, \bibinfo
  {author} {\bibfnamefont {R.~J.}\ \bibnamefont {Goodyear}},\ and\ \bibinfo
  {author} {\bibfnamefont {G.~P.}\ \bibnamefont {Richardson}},\ }\bibfield
  {title} {\bibinfo {title} {Sharpened cochlear tuning in a mouse with a
  genetically modified tectorial membrane},\ }\href
  {https://doi.org/10.1038/nn1828} {\bibfield  {journal} {\bibinfo  {journal}
  {Nat. Neurosci.}\ }\textbf {\bibinfo {volume} {10}},\ \bibinfo {pages} {215}
  (\bibinfo {year} {2007})}\BibitemShut {NoStop}%
\bibitem [{\citenamefont {Sellon}\ \emph {et~al.}(2014)\citenamefont {Sellon},
  \citenamefont {Ghaffari}, \citenamefont {Farrahi}, \citenamefont
  {Richardson},\ and\ \citenamefont {Freeman}}]{sellon2014}%
  \BibitemOpen
  \bibfield  {author} {\bibinfo {author} {\bibfnamefont {J.~B.}\ \bibnamefont
  {Sellon}}, \bibinfo {author} {\bibfnamefont {R.}~\bibnamefont {Ghaffari}},
  \bibinfo {author} {\bibfnamefont {S.}~\bibnamefont {Farrahi}}, \bibinfo
  {author} {\bibfnamefont {G.~P.}\ \bibnamefont {Richardson}},\ and\ \bibinfo
  {author} {\bibfnamefont {D.~M.}\ \bibnamefont {Freeman}},\ }\bibfield
  {title} {\bibinfo {title} {Porosity controls spread of excitation in
  tectorial membrane traveling waves},\ }\href
  {https://doi.org/10.1016/j.bpj.2014.02.012} {\bibfield  {journal} {\bibinfo
  {journal} {Biophys. J.}\ }\textbf {\bibinfo {volume} {106}},\ \bibinfo
  {pages} {1406} (\bibinfo {year} {2014})}\BibitemShut {NoStop}%
\bibitem [{\citenamefont {Cheatham}\ \emph {et~al.}(2014)\citenamefont
  {Cheatham}, \citenamefont {Goodyear}, \citenamefont {Homma}, \citenamefont
  {Legan}, \citenamefont {Korchagina}, \citenamefont {Naskar}, \citenamefont
  {Siegel}, \citenamefont {Dallos}, \citenamefont {Zheng},\ and\ \citenamefont
  {Richardson}}]{cheatham2014}%
  \BibitemOpen
  \bibfield  {author} {\bibinfo {author} {\bibfnamefont {M.~A.}\ \bibnamefont
  {Cheatham}}, \bibinfo {author} {\bibfnamefont {R.~J.}\ \bibnamefont
  {Goodyear}}, \bibinfo {author} {\bibfnamefont {K.}~\bibnamefont {Homma}},
  \bibinfo {author} {\bibfnamefont {P.~K.}\ \bibnamefont {Legan}}, \bibinfo
  {author} {\bibfnamefont {J.}~\bibnamefont {Korchagina}}, \bibinfo {author}
  {\bibfnamefont {S.}~\bibnamefont {Naskar}}, \bibinfo {author} {\bibfnamefont
  {J.~H.}\ \bibnamefont {Siegel}}, \bibinfo {author} {\bibfnamefont
  {P.}~\bibnamefont {Dallos}}, \bibinfo {author} {\bibfnamefont
  {J.}~\bibnamefont {Zheng}},\ and\ \bibinfo {author} {\bibfnamefont {G.~P.}\
  \bibnamefont {Richardson}},\ }\bibfield  {title} {\bibinfo {title} {Loss of
  the tectorial membrane protein {CEACAM16} enhances spontaneous,
  stimulus-frequency, and transiently evoked otoacoustic emissions},\ }\href
  {https://doi.org/10.1523/JNEUROSCI.1256-14.2014} {\bibfield  {journal}
  {\bibinfo  {journal} {J. Neurosci.}\ }\textbf {\bibinfo {volume} {34}},\
  \bibinfo {pages} {10325} (\bibinfo {year} {2014})}\BibitemShut {NoStop}%
\bibitem [{\citenamefont {Cheatham}\ \emph {et~al.}(2018)\citenamefont
  {Cheatham}, \citenamefont {Zhou}, \citenamefont {Goodyear}, \citenamefont
  {Dallos},\ and\ \citenamefont {Richardson}}]{cheatham2018}%
  \BibitemOpen
  \bibfield  {author} {\bibinfo {author} {\bibfnamefont {M.~A.}\ \bibnamefont
  {Cheatham}}, \bibinfo {author} {\bibfnamefont {Y.}~\bibnamefont {Zhou}},
  \bibinfo {author} {\bibfnamefont {R.~J.}\ \bibnamefont {Goodyear}}, \bibinfo
  {author} {\bibfnamefont {P.}~\bibnamefont {Dallos}},\ and\ \bibinfo {author}
  {\bibfnamefont {G.~P.}\ \bibnamefont {Richardson}},\ }\bibfield  {title}
  {\bibinfo {title} {Spontaneous otoacoustic emissions in {{Tecta}$^{\rm
  Y1870C/+}$} mice reflect changes in cochlear amplification and how it is
  controlled by the tectorial membrane},\ }\href
  {https://doi.org/10.1523/ENEURO.0314-18.2018} {\bibfield  {journal} {\bibinfo
   {journal} {eNeuro}\ }\textbf {\bibinfo {volume} {5}},\ \bibinfo {pages}
  {e0314} (\bibinfo {year} {2018})}\BibitemShut {NoStop}%
\bibitem [{\citenamefont {Cooper}\ \emph {et~al.}(2018)\citenamefont {Cooper},
  \citenamefont {Vavakou},\ and\ \citenamefont {van~der Heijden}}]{cooper2018}%
  \BibitemOpen
  \bibfield  {author} {\bibinfo {author} {\bibfnamefont {N.~P.}\ \bibnamefont
  {Cooper}}, \bibinfo {author} {\bibfnamefont {A.}~\bibnamefont {Vavakou}},\
  and\ \bibinfo {author} {\bibfnamefont {M.}~\bibnamefont {van~der Heijden}},\
  }\bibfield  {title} {\bibinfo {title} {Vibration hotspots reveal longitudinal
  funneling of sound-evoked motion in the mammalian cochlea},\ }\href
  {https://doi.org/10.1038/s41467-018-05483-z} {\bibfield  {journal} {\bibinfo
  {journal} {Nat. Commun.}\ }\textbf {\bibinfo {volume} {9}},\ \bibinfo {pages}
  {3054} (\bibinfo {year} {2018})}\BibitemShut {NoStop}%
\bibitem [{\citenamefont {Meenderink}\ and\ \citenamefont
  {Dong}(2022)}]{meenderink2022}%
  \BibitemOpen
  \bibfield  {author} {\bibinfo {author} {\bibfnamefont {S.~W.~F.}\
  \bibnamefont {Meenderink}}\ and\ \bibinfo {author} {\bibfnamefont
  {W.}~\bibnamefont {Dong}},\ }\bibfield  {title} {\bibinfo {title} {Organ of
  {C}orti vibrations are dominated by longitudinal motion in vivo},\ }\href
  {https://doi.org/10.1038/s42003-022-04234-7} {\bibfield  {journal} {\bibinfo
  {journal} {Commun. Biol.}\ }\textbf {\bibinfo {volume} {5}},\ \bibinfo
  {pages} {1285} (\bibinfo {year} {2022})}\BibitemShut {NoStop}%
\bibitem [{\citenamefont {Frost}\ \emph {et~al.}(2023)\citenamefont {Frost},
  \citenamefont {Strimbu},\ and\ \citenamefont {Olson}}]{frost2023}%
  \BibitemOpen
  \bibfield  {author} {\bibinfo {author} {\bibfnamefont {B.~L.}\ \bibnamefont
  {Frost}}, \bibinfo {author} {\bibfnamefont {C.~E.}\ \bibnamefont {Strimbu}},\
  and\ \bibinfo {author} {\bibfnamefont {E.~S.}\ \bibnamefont {Olson}},\
  }\bibfield  {title} {\bibinfo {title} {Reconstruction of
  transverse-longitudinal vibrations in the organ of {C}orti complex via
  optical coherence tomography},\ }\href {https://doi.org/10.1121/10.0017345}
  {\bibfield  {journal} {\bibinfo  {journal} {J. Acoust. Soc. Am.}\ }\textbf
  {\bibinfo {volume} {153}},\ \bibinfo {pages} {1347} (\bibinfo {year}
  {2023})}\BibitemShut {NoStop}%
\bibitem [{\citenamefont {Meenderink}\ \emph {et~al.}(2025)\citenamefont
  {Meenderink}, \citenamefont {van~der Heijden},\ and\ \citenamefont
  {Dong}}]{meenderink2025}%
  \BibitemOpen
  \bibfield  {author} {\bibinfo {author} {\bibfnamefont {S.~W.~F.}\
  \bibnamefont {Meenderink}}, \bibinfo {author} {\bibfnamefont
  {M.}~\bibnamefont {van~der Heijden}},\ and\ \bibinfo {author} {\bibfnamefont
  {W.}~\bibnamefont {Dong}},\ }\bibfield  {title} {\bibinfo {title}
  {Longitudinal vibrations in the organ of {C}orti are limited to its core},\
  }\href {https://doi.org/10.1007/s10162-025-01017-9} {\bibfield  {journal}
  {\bibinfo  {journal} {J. Assoc. Res. Otolaryngol.}\ }\textbf {\bibinfo
  {volume} {26}},\ \bibinfo {pages} {641} (\bibinfo {year} {2025})}\BibitemShut
  {NoStop}%
\bibitem [{\citenamefont {Alto{\`e}}\ \emph {et~al.}(2022)\citenamefont
  {Alto{\`e}}, \citenamefont {Dewey}, \citenamefont {Charaziak}, \citenamefont
  {Oghalai},\ and\ \citenamefont {Shera}}]{altoe2022}%
  \BibitemOpen
  \bibfield  {author} {\bibinfo {author} {\bibfnamefont {A.}~\bibnamefont
  {Alto{\`e}}}, \bibinfo {author} {\bibfnamefont {J.~B.}\ \bibnamefont
  {Dewey}}, \bibinfo {author} {\bibfnamefont {K.~K.}\ \bibnamefont
  {Charaziak}}, \bibinfo {author} {\bibfnamefont {J.~S.}\ \bibnamefont
  {Oghalai}},\ and\ \bibinfo {author} {\bibfnamefont {C.~A.}\ \bibnamefont
  {Shera}},\ }\bibfield  {title} {\bibinfo {title} {Overturning the mechanisms
  of cochlear amplification via area deformations of the organ of {C}orti},\
  }\href {https://doi.org/10.1121/10.0014794} {\bibfield  {journal} {\bibinfo
  {journal} {J. Acoust. Soc. Am.}\ }\textbf {\bibinfo {volume} {152}},\
  \bibinfo {pages} {2227} (\bibinfo {year} {2022})}\BibitemShut {NoStop}%
\bibitem [{\citenamefont {Guinan}\ \emph {et~al.}(2025)\citenamefont {Guinan},
  \citenamefont {Cho},\ and\ \citenamefont {Puria}}]{guinan2025}%
  \BibitemOpen
  \bibfield  {author} {\bibinfo {author} {\bibfnamefont {J.~J.}\ \bibnamefont
  {Guinan}}, \bibinfo {author} {\bibfnamefont {N.~H.}\ \bibnamefont {Cho}},\
  and\ \bibinfo {author} {\bibfnamefont {S.}~\bibnamefont {Puria}},\ }\bibfield
   {title} {\bibinfo {title} {The reduced cortilymph flow path in the
  short-wave region allows outer hair cells to produce focused traveling-wave
  amplification},\ }\href {https://doi.org/10.1007/s10162-025-00976-3}
  {\bibfield  {journal} {\bibinfo  {journal} {J. Assoc. Res. Otolaryngol.}\
  }\textbf {\bibinfo {volume} {26}},\ \bibinfo {pages} {49} (\bibinfo {year}
  {2025})}\BibitemShut {NoStop}%
\bibitem [{\citenamefont {Murakami}(2026)}]{murakami2026}%
  \BibitemOpen
  \bibfield  {author} {\bibinfo {author} {\bibfnamefont {Y.}~\bibnamefont
  {Murakami}},\ }\href@noop {} {\bibinfo {title} {Auditory frequency analysis
  as an active dissipative process}} (\bibinfo {year} {2026}),\ \Eprint
  {https://arxiv.org/abs/2602.05147} {arXiv:2602.05147} \BibitemShut {NoStop}%
\bibitem [{\citenamefont {M{\"u}ller}(1996)}]{muller1996}%
  \BibitemOpen
  \bibfield  {author} {\bibinfo {author} {\bibfnamefont {M.}~\bibnamefont
  {M{\"u}ller}},\ }\bibfield  {title} {\bibinfo {title} {The cochlear
  place-frequency map of the adult and developing {M}ongolian gerbil},\ }\href
  {https://doi.org/10.1016/0378-5955(95)00230-8} {\bibfield  {journal}
  {\bibinfo  {journal} {Hear. Res.}\ }\textbf {\bibinfo {volume} {94}},\
  \bibinfo {pages} {148} (\bibinfo {year} {1996})}\BibitemShut {NoStop}%
\bibitem [{\citenamefont {Edge}\ \emph {et~al.}(1998)\citenamefont {Edge},
  \citenamefont {Evans}, \citenamefont {Pearce}, \citenamefont {Richter},
  \citenamefont {Hu},\ and\ \citenamefont {Dallos}}]{edge1998}%
  \BibitemOpen
  \bibfield  {author} {\bibinfo {author} {\bibfnamefont {R.~M.}\ \bibnamefont
  {Edge}}, \bibinfo {author} {\bibfnamefont {B.~N.}\ \bibnamefont {Evans}},
  \bibinfo {author} {\bibfnamefont {M.}~\bibnamefont {Pearce}}, \bibinfo
  {author} {\bibfnamefont {C.~P.}\ \bibnamefont {Richter}}, \bibinfo {author}
  {\bibfnamefont {X.}~\bibnamefont {Hu}},\ and\ \bibinfo {author}
  {\bibfnamefont {P.}~\bibnamefont {Dallos}},\ }\bibfield  {title} {\bibinfo
  {title} {Morphology of the unfixed cochlea},\ }\href
  {https://doi.org/10.1016/S0378-5955(98)00090-2} {\bibfield  {journal}
  {\bibinfo  {journal} {Hear. Res.}\ }\textbf {\bibinfo {volume} {124}},\
  \bibinfo {pages} {1} (\bibinfo {year} {1998})}\BibitemShut {NoStop}%
\bibitem [{\citenamefont {Vold{\v{r}}ich}(1978)}]{voldrich1978}%
  \BibitemOpen
  \bibfield  {author} {\bibinfo {author} {\bibfnamefont {L.}~\bibnamefont
  {Vold{\v{r}}ich}},\ }\bibfield  {title} {\bibinfo {title} {Mechanical
  properties of basilar membrane},\ }\href
  {https://doi.org/10.3109/00016487809107511} {\bibfield  {journal} {\bibinfo
  {journal} {Acta Otolaryngol.}\ }\textbf {\bibinfo {volume} {86}},\ \bibinfo
  {pages} {331} (\bibinfo {year} {1978})}\BibitemShut {NoStop}%
\bibitem [{\citenamefont {Ren}\ and\ \citenamefont {Nuttall}(2001)}]{ren2001}%
  \BibitemOpen
  \bibfield  {author} {\bibinfo {author} {\bibfnamefont {T.}~\bibnamefont
  {Ren}}\ and\ \bibinfo {author} {\bibfnamefont {A.~L.}\ \bibnamefont
  {Nuttall}},\ }\bibfield  {title} {\bibinfo {title} {Basilar membrane
  vibration in the basal turn of the sensitive gerbil cochlea},\ }\href
  {https://doi.org/10.1016/S0378-5955(00)00211-2} {\bibfield  {journal}
  {\bibinfo  {journal} {Hear. Res.}\ }\textbf {\bibinfo {volume} {151}},\
  \bibinfo {pages} {48} (\bibinfo {year} {2001})}\BibitemShut {NoStop}%
\bibitem [{\citenamefont {Thorne}\ \emph {et~al.}(1999)\citenamefont {Thorne},
  \citenamefont {Salt}, \citenamefont {DeMott}, \citenamefont {Henson},
  \citenamefont {Henson},\ and\ \citenamefont {Gewalt}}]{thorne1999}%
  \BibitemOpen
  \bibfield  {author} {\bibinfo {author} {\bibfnamefont {M.}~\bibnamefont
  {Thorne}}, \bibinfo {author} {\bibfnamefont {A.~N.}\ \bibnamefont {Salt}},
  \bibinfo {author} {\bibfnamefont {J.~E.}\ \bibnamefont {DeMott}}, \bibinfo
  {author} {\bibfnamefont {M.~M.}\ \bibnamefont {Henson}}, \bibinfo {author}
  {\bibfnamefont {O.~W.}\ \bibnamefont {Henson}},\ and\ \bibinfo {author}
  {\bibfnamefont {S.~L.}\ \bibnamefont {Gewalt}},\ }\bibfield  {title}
  {\bibinfo {title} {Cochlear fluid space dimensions for six species derived
  from reconstructions of three-dimensional magnetic resonance images},\ }\href
  {https://doi.org/10.1097/00005537-199910000-00021} {\bibfield  {journal}
  {\bibinfo  {journal} {Laryngoscope}\ }\textbf {\bibinfo {volume} {109}},\
  \bibinfo {pages} {1661} (\bibinfo {year} {1999})}\BibitemShut {NoStop}%
\bibitem [{\citenamefont {Dewey}\ \emph {et~al.}(2019)\citenamefont {Dewey},
  \citenamefont {Applegate},\ and\ \citenamefont {Oghalai}}]{dewey2019}%
  \BibitemOpen
  \bibfield  {author} {\bibinfo {author} {\bibfnamefont {J.~B.}\ \bibnamefont
  {Dewey}}, \bibinfo {author} {\bibfnamefont {B.~E.}\ \bibnamefont
  {Applegate}},\ and\ \bibinfo {author} {\bibfnamefont {J.~S.}\ \bibnamefont
  {Oghalai}},\ }\bibfield  {title} {\bibinfo {title} {Amplification and
  suppression of traveling waves along the mouse organ of {Corti}: Evidence for
  spatial variation in the longitudinal coupling of outer hair cell-generated
  forces},\ }\href {https://doi.org/10.1523/JNEUROSCI.2608-18.2019} {\bibfield
  {journal} {\bibinfo  {journal} {J. Neurosci.}\ }\textbf {\bibinfo {volume}
  {39}},\ \bibinfo {pages} {1805} (\bibinfo {year} {2019})}\BibitemShut
  {NoStop}%
\bibitem [{\citenamefont {Fisher}\ \emph {et~al.}(2012)\citenamefont {Fisher},
  \citenamefont {Nin}, \citenamefont {Reichenbach}, \citenamefont {Uthaiah},\
  and\ \citenamefont {Hudspeth}}]{fisher2012}%
  \BibitemOpen
  \bibfield  {author} {\bibinfo {author} {\bibfnamefont {J.~A.~N.}\
  \bibnamefont {Fisher}}, \bibinfo {author} {\bibfnamefont {F.}~\bibnamefont
  {Nin}}, \bibinfo {author} {\bibfnamefont {T.}~\bibnamefont {Reichenbach}},
  \bibinfo {author} {\bibfnamefont {R.~C.}\ \bibnamefont {Uthaiah}},\ and\
  \bibinfo {author} {\bibfnamefont {A.~J.}\ \bibnamefont {Hudspeth}},\
  }\bibfield  {title} {\bibinfo {title} {The spatial pattern of cochlear
  amplification},\ }\href {https://doi.org/10.1016/j.neuron.2012.09.031}
  {\bibfield  {journal} {\bibinfo  {journal} {Neuron}\ }\textbf {\bibinfo
  {volume} {76}},\ \bibinfo {pages} {989} (\bibinfo {year} {2012})}\BibitemShut
  {NoStop}%
\bibitem [{\citenamefont {Perdigou}\ and\ \citenamefont
  {Audoly}(2016)}]{perdigou2016}%
  \BibitemOpen
  \bibfield  {author} {\bibinfo {author} {\bibfnamefont {C.}~\bibnamefont
  {Perdigou}}\ and\ \bibinfo {author} {\bibfnamefont {B.}~\bibnamefont
  {Audoly}},\ }\bibfield  {title} {\bibinfo {title} {The viscous curtain:
  General formulation and finite-element solution for the stability of flowing
  viscous sheets},\ }\href {https://doi.org/10.1016/j.jmps.2016.07.015}
  {\bibfield  {journal} {\bibinfo  {journal} {J. Mech. Phys. Solids}\ }\textbf
  {\bibinfo {volume} {96}},\ \bibinfo {pages} {291} (\bibinfo {year}
  {2016})}\BibitemShut {NoStop}%
\bibitem [{\citenamefont {Babbs}(2011)}]{babbs2011}%
  \BibitemOpen
  \bibfield  {author} {\bibinfo {author} {\bibfnamefont {C.~F.}\ \bibnamefont
  {Babbs}},\ }\bibfield  {title} {\bibinfo {title} {Quantitative reappraisal of
  the {H}elmholtz--{G}uyton resonance theory of frequency tuning in the
  cochlea},\ }\href {https://doi.org/10.1155/2011/435135} {\bibfield  {journal}
  {\bibinfo  {journal} {J. Biophys.}\ }\textbf {\bibinfo {volume} {2011}},\
  \bibinfo {pages} {435135} (\bibinfo {year} {2011})}\BibitemShut {NoStop}%
\bibitem [{\citenamefont {Vavakou}\ \emph {et~al.}(2019)\citenamefont
  {Vavakou}, \citenamefont {Cooper},\ and\ \citenamefont {van~der
  Heijden}}]{vavakou2019}%
  \BibitemOpen
  \bibfield  {author} {\bibinfo {author} {\bibfnamefont {A.}~\bibnamefont
  {Vavakou}}, \bibinfo {author} {\bibfnamefont {N.~P.}\ \bibnamefont
  {Cooper}},\ and\ \bibinfo {author} {\bibfnamefont {M.}~\bibnamefont {van~der
  Heijden}},\ }\bibfield  {title} {\bibinfo {title} {The frequency limit of
  outer hair cell motility measured in vivo},\ }\href
  {https://doi.org/10.7554/eLife.47667} {\bibfield  {journal} {\bibinfo
  {journal} {eLife}\ }\textbf {\bibinfo {volume} {8}},\ \bibinfo {pages}
  {e47667} (\bibinfo {year} {2019})}\BibitemShut {NoStop}%
\bibitem [{\citenamefont {van~der Heijden}\ and\ \citenamefont
  {Vavakou}(2022)}]{vanderheijden2022}%
  \BibitemOpen
  \bibfield  {author} {\bibinfo {author} {\bibfnamefont {M.}~\bibnamefont
  {van~der Heijden}}\ and\ \bibinfo {author} {\bibfnamefont {A.}~\bibnamefont
  {Vavakou}},\ }\bibfield  {title} {\bibinfo {title} {Rectifying and sluggish:
  Outer hair cells as regulators rather than amplifiers},\ }\href
  {https://doi.org/10.1016/j.heares.2021.108367} {\bibfield  {journal}
  {\bibinfo  {journal} {Hear. Res.}\ }\textbf {\bibinfo {volume} {423}},\
  \bibinfo {pages} {108367} (\bibinfo {year} {2022})}\BibitemShut {NoStop}%
\bibitem [{\citenamefont {Dewey}\ \emph {et~al.}(2021)\citenamefont {Dewey},
  \citenamefont {Alto{\`e}}, \citenamefont {Shera}, \citenamefont {Applegate},\
  and\ \citenamefont {Oghalai}}]{dewey2021}%
  \BibitemOpen
  \bibfield  {author} {\bibinfo {author} {\bibfnamefont {J.~B.}\ \bibnamefont
  {Dewey}}, \bibinfo {author} {\bibfnamefont {A.}~\bibnamefont {Alto{\`e}}},
  \bibinfo {author} {\bibfnamefont {C.~A.}\ \bibnamefont {Shera}}, \bibinfo
  {author} {\bibfnamefont {B.~E.}\ \bibnamefont {Applegate}},\ and\ \bibinfo
  {author} {\bibfnamefont {J.~S.}\ \bibnamefont {Oghalai}},\ }\bibfield
  {title} {\bibinfo {title} {Cochlear outer hair cell electromotility enhances
  organ of {C}orti motion on a cycle-by-cycle basis at high frequencies in
  vivo},\ }\href {https://doi.org/10.1073/pnas.2025206118} {\bibfield
  {journal} {\bibinfo  {journal} {Proc. Natl. Acad. Sci. U.S.A.}\ }\textbf
  {\bibinfo {volume} {118}},\ \bibinfo {pages} {e2025206118} (\bibinfo {year}
  {2021})}\BibitemShut {NoStop}%
\end{thebibliography}%

\end{document}